\RequirePackage{silence}
\documentclass{aa}

\usepackage[colorlinks=true, linkcolor=blue, citecolor=blue, filecolor=blue, urlcolor=blue, breaklinks=true]{hyperref}

\usepackage{lastpage}
\usepackage{textcomp}
\usepackage{gensymb}
\usepackage{xcolor}
\usepackage{lipsum}
\usepackage{graphicx}
\usepackage{placeins}
\usepackage{cleveref}
\usepackage[normalem]{ulem}

\usepackage{natbib,twoopt}
\bibpunct{(}{)}{;}{a}{}{,} 

\def\out{\mathrm{out}}
\usepackage{txfonts}

\begin{document}

   \title{3D simulations of AGB stellar winds } 
   \subtitle{III. Pulsation-driven outflows}

   \author{O.~Vermeulen\inst{1}\corrauth{owen.vermeulen@kuleuven.be} \and L.~Siess\inst{2} \email{lionel.siess@ulb.be} \and F.~A.~Driessen\inst{1} \email{florian.driessen@kuleuven.be} \and C.~Landri\inst{1} \email{camille.landri@kuleuven.be} \and M.~Esseldeurs\inst{1} \email{mats.esseldeurs@kuleuven.be} \and D.~Dionese\inst{2,3} \email{davide.dionese@ulb.be} \and L.~Decin\inst{1} \email{leen.decin@kuleuven.be}}

   \institute{Institute of Astronomy, KU Leuven, Celestijnenlaan 200D, 3001 Leuven, Belgium 
         \and
    Institut d’Astronomie et d’Astrophysique, Université Libre de Bruxelles (BLU-ULB), CP 226, 1050 Brussels, Belgium 
        \and
    Astronomical Observatory, University of Warsaw, Al. Ujazdowskie 4, 00-478 Warsaw, Poland
    }

   \date{Received / Accepted}
 
  \abstract 
    {At the end of their lives, low- to intermediate-mass stars pass through the asymptotic giant branch (AGB) phase. During this phase, AGB stars lose a large amount of mass through a pulsation-enhanced dust-driven wind. High angular resolution observations reveal that a variety of complexities can arise in these outflows, linked to the presence of (sub-)stellar companions. Modelling these outflows is complex as multiple physical mechanisms, operating at various geometrical scales, need to be implemented.}
   {We improve upon the wind-launching mechanism within the smoothed particle hydrodynamics code \textsc{Phantom}, replacing the free-wind approach with a wind that is driven by a combination of pulsations and radiation pressure on dust.}
   {We present the implementation of pulsations inside \textsc{Phantom}. Pulsations are modelled by using a piston that oscillates spherically symmetric inside an initially hydrostatic atmosphere. Pulsations initiate the outflow, which is then further accelerated by radiation pressure on dust, modelled with a simple prescription. A novel particle injection scheme is implemented to allow the atmosphere to be replenished to continuously drive shock waves.}
   {We run a small grid of single-star models with varying pulsation and dust parameters, and compare the models to prior results to validate the implementation. The resulting terminal wind velocities are in line with the expectations from the observations. A small set of binary models is run with different orbital and pulsation parameters, to showcase the morphologies produced with our new implementation. The addition of pulsations introduces more complexity in the outflows compared to the free-wind approach. In the orbital plane, pronounced spiral arms are observed, superposed with the shock fronts from the pulsations. A secondary spiral arm can emerge as the pulsation shock waves merge. In close binaries, wind Roche lobe overflow (WRLOF) is observed, creating a flared accretion disk. The inclusion of pulsations introduces temporal variations in both the disk radius and mass. For wider binaries, the effect of pulsations is marginal, and the results approach those of free-wind models.}
   {Pulsations are an important ingredient in the modelling of AGB outflows. The morphology of especially close binaries is changed significantly compared to previously used free-wind models as the interaction between the companion and the outflowing material is changed. More accurate cooling and dust treatments, as well as detailed chemistry and coupling with a better radiation pressure treatment,  are needed to further refine the modelling of the wind-launching regime.}
   

    \authorrunning{O. Vermeulen et al.}
    \titlerunning{3D simulations of AGB stellar winds — III. Pulsation-driven outflows}

   \maketitle

\nolinenumbers
\section{Introduction}
\label{section:introduction}
Stars with initial masses between 0.8 and 8 $\mathrm{M}_\odot$ pass through the asymptotic giant branch (AGB) stage at the end of their lives. During this stage, the star loses mass via a stellar wind at rates ranging between $10^{-8}$ and $10^{-5}\,\mathrm{M}_{\odot}\,\mathrm{yr}^{-1}$, and terminal wind speeds of a few to several tens of $\mathrm{km\,s^{-1}}$ \citep{Habing2004,Ramstedt2008}. It is believed that AGB winds are launched due to a combination of convection, pulsations, and radiation pressure on dust. Large-scale convection and pulsations lift material into cooler layers of the atmosphere, where dust can condense, and stellar radiation pressure acting on the dust grains then accelerates them outwards  \citep{Freytag2008,Hofner2018,Freytag2023}. The collisions between dust and gas couple their motions, producing an efficient mass-loss process \citep{Lamers1999}. In addition, AGB stars can undergo dredge-ups, bringing enriched material up to the outer layers, from where it is ejected into the interstellar medium (ISM). Overall, AGB stars contribute $\sim 85\%$ of the gas and $\sim 35\%$ of the dust injected into the ISM \citep{Tielens2005}.  

High-resolution imaging reveals that AGB outflows harbour a variety of complex morphologies, challenging the long-standing view that these objects are predominantly symmetric \citep[see, e.g.][]{Maercker2016, Kervella2016, Homan2018, Decin2020}. The presence of arcs, shells, and spirals is often interpreted as signatures of an unseen binary companion shaping the outflow as the system orbits its common centre of mass (CoM). This paradigm agrees with the results of observations at earlier stages, as the binary fraction of AGB progenitors is found to be above $\sim50\%$, even reaching $\sim100\%$ when planetary companions are also included in the binarity rate \citep{Moe2017}.
Similarly, strong asymmetries are observed in post-AGB systems, and can likewise be attributed to the presence of a companion \citep{vanWinckel2003, Bollen2022}. Additionally, interactions between the companion and the outflow can alter the composition of the secondary star, as it can accrete the enriched material that the AGB star is expelling. This allows for the creation of chemically peculiar stars, such as carbon-enhanced metal-poor (CEMP), barium, and CH stars, which have all been confirmed to belong to binary systems \citep{McClure1980,Starkenburg2014,Jorissen1998,Jorissen2019}. 

The presence of companions was first explored numerically by \citet{Theuns1993} and \citet{Mastrodemos1998,Mastrodemos1999}. These studies already showed the emergence of pronounced spiral structures in the orbital plane. Since then, numerous studies have explored the presence of companions using 3D hydrodynamical modelling, using both grid-based and particle-based codes. Most of these studies use the so-called free-wind approach, where the gravity of the AGB star is artificially balanced to obtain mass ejection \citep[see, e.g.][]{Liu2017, Saladino2018, Saladino2019a, Saladino2019b, Maes2021, Malfait2021, Malfait2024a, Malfait2024b}. Models with a more detailed wind-launching mechanism, including pulsations, have been limited primarily to 1D or 2D models \citep[see, e.g.][]{Bowen1988, WangWilson2012,Hofner2016}, and only a small number of works have explored pulsations in 3D models. Among these, \citet{Chen2017, Chen2020} introduced temporal pulsations using a grid-based methodology, while to our knowledge, only \citet{Aydi2022} have done so within a smoothed particle hydrodynamics (SPH) framework. In these approaches, the pulsation is triggered by a prescribed inner boundary motion, which contrasts with self-consistent models such as those of \cite{Freytag2023} where pulsation emerges naturally from the simulation.

This paper presents the latest developments in the AGB wind framework implemented in the SPH code \textsc{Phantom}\footnote{\url{https://phantomsph.github.io/}}. The free-wind setup, including dust nucleation,  was first introduced in \citet{Siess2022} and used in a binary context in \citet{Maes2021} and \citet{Malfait2021}. Subsequent improvements to the treatment of radiative transfer were presented in \citet{Esseldeurs2023}. In the present work, we introduce stellar pulsations in our models using a piston approach, a key step towards more realistic wind driving. Although this implementation is similar in spirit to that of \citet{Aydi2022}, their models were restricted to adiabatic conditions and substellar companions. Here, we instead include radiative cooling and consider stellar-mass companions, enabling a more realistic treatment of wind–binary interactions and mass transfer. This paper focuses on the implementation of the pulsations, validating single-star simulations, and the impact on the overall morphology of binary systems. An in-depth study of angular momentum and mass transfer and their impact on orbital evolution will be presented in a forthcoming paper.

The paper is organized as follows. In Sect.~\ref{section:method} we describe the numerical implementation of pulsations and our treatments of cooling and radiation pressure on dust grains. In Sect.~\ref{section:resultssinglestar}, we present the single-star models and compare the results with established 1D models. The binary models are shown in Sect.~\ref{section:binarymodels}. In Sect.~\ref{section:discussion} we compare our results with the free-wind models and discuss the limitations of our models. We summarize and conclude in Sect.~\ref{section:conclusion}.

\section{Methodology}
\label{section:method}

\subsection{Smoothed particle hydrodynamics}
\label{method:sph}
We used the open-source smoothed particle hydrodynamics (SPH) code \textsc{Phantom} \citep{Price2018} to model the outflows of AGB stars. The hydrodynamic equations for SPH are given by 
\begin{equation}
\label{eq:rho}
    \rho_i = \sum_j m_j W\left( \left| \boldsymbol{r}_i - \boldsymbol{r}_j \right|, h_i \right),
\end{equation}
\begin{equation}
\label{eq:v}
\medmuskip=2mu \thickmuskip=3mu
\frac{\mathrm{d}\boldsymbol{\varv}_i}{\mathrm{d}t} = -\sum_j m_j \left[ \frac{P_i + q_{ij}^i}{\rho_i^2 \Omega_i}\nabla_i W_{ij}(h_i) + \frac{P_j + q_{ji}^j}{\rho_j^2 \Omega_j}\nabla_i W_{ij}(h_j) \right] +  \boldsymbol{a}_{\mathrm{ext}},
\end{equation}
\begin{equation}
\label{eq:u}
    \frac{\mathrm{d}u_i}{\mathrm{d}t} = \frac{P_i}{\rho_i^2 \Omega_i} \sum_j m_j \boldsymbol{\varv}_{ij} \cdot \nabla_i W_{ij}(h_i) + \Lambda_{\mathrm{shock}} + \Lambda_{\mathrm{cool}},
\end{equation}
where the indices $i$ and $j$ refer to a given SPH particle and its neighbours, respectively. Each particle in the simulation is characterized by the following quantities: the local density $\rho_i$, a constant mass $m_i$, its smoothing length $h_i$, its position $\boldsymbol{r}_i$, its velocity $\boldsymbol{\varv}_i$, the pressure $P_i$, the viscous pressure $q_{ij}^i$, and the internal energy $u_i$. The smoothing length $h_i$ is related to the local number density, $n_i$, through $h_i = h_\mathrm{fact}n_i^{-1/3}$, with $h_\mathrm{fact}$ a proportionality factor.  In the above equations, $W$ denotes the smoothing kernel, $\nabla_i W_{ij}$ its gradient with respect to the position of particle $i$, and $\Omega_i$ a correction factor that accounts for the dependence of the kernel on the smoothing length. Finally, $\boldsymbol{a}_\mathrm{ext}$ represents the acceleration due to external forces (see Sect.~\ref{method:dust}), while $\Lambda_{\mathrm{shock}}$ and $\Lambda_{\mathrm{cool}}$ denote shock heating and cooling terms, respectively (see Sect.~\ref{method:cooling}). 

The viscous pressure $q_{ij}^i$ is given by 
\begin{equation}
q^i_{ij} =
\begin{cases}
-\dfrac{1}{2}\rho_i \varv_{\mathrm{sig},i}\, \boldsymbol{\varv}_{ij}\cdot\hat{\boldsymbol{r}}_{ij}, & \boldsymbol{\varv}_{ij}\cdot\hat{\boldsymbol{r}}_{ij} < 0, \\[2mm]
0, & \text{otherwise},
\end{cases}
\end{equation}
where $\boldsymbol{\varv}_{ij} \equiv \boldsymbol{\varv}_i - \boldsymbol{\varv}_j$, and $\hat{\boldsymbol{r}}_{ij} \equiv (\boldsymbol{r}_i - \boldsymbol{r}_j)/|\boldsymbol{r}_i - \boldsymbol{r}_j|$ is the unit vector connecting the two particles. The quantity $\varv_{\mathrm{sig}}$ is the signal speed, given by 
\begin{equation}
\varv_{\mathrm{sig},i} = \alpha_i^{\mathrm{AV}} c_{\mathrm{s},i} + \beta^{\mathrm{AV}} |\boldsymbol{\varv}_{ij}\cdot\hat{\boldsymbol{r}}_{ij}|,
\end{equation}
with $c_{\mathrm{s},i}$ the sound speed of particle $i$, and $\alpha_i^{\mathrm{AV}}$ and $\beta^{\mathrm{AV}}$ the artificial viscosity terms, where $\alpha^{\mathrm{AV}}_i \in [0, \alpha^{\mathrm{AV}}_\mathrm{max}]$, which is controlled by a switch \citep{Morris1997,CullenDehnen2010}. For all simulations, we opt for the default values, $\alpha^{\mathrm{AV}}_\mathrm{max} = 1$ and $ \beta^{\mathrm{AV}} = 2$, in order to avoid oversmoothing the shock waves. In Appendix~\ref{appendixA}, different values of these parameters are tested, as the shock structures depend on their choice.

For the smoothing kernel $W$, the $C^6$ Wendland kernel is used \citep{wendland1995}, with $h_\mathrm{fact} = 2.2$ and $R_\mathrm{kern}=2$, where $R_\mathrm{kern}$ is the dimensionless cut-off radius for the kernel, that is, the summations in Eqs.~\eqref{eq:rho}--\eqref{eq:u} run over neighbouring particles within a radius $R_\mathrm{kern}h$, giving an average of 356 neighbours \citep{Price2018}. Test simulations at high resolutions for kernels with more compact support (such as the widely used cubic spline $M_4$) showed numerical instabilities building up over time near the piston, leading to non-spherical pulsations. These are largely suppressed by switching to the $C^6$ kernel. The exact origin of these instabilities is unclear, but could be related to discontinuities in pressure and density, as the instabilities presented in \citet{Read2010}. 

The system of equations is closed by assuming an ideal gas equation of state, given by
\begin{equation}
\label{eq:eos}
    P = (\gamma - 1)\rho u,
\end{equation}
with $\gamma$ the adiabatic index. The gas temperature is obtained using 
\begin{equation}
\label{eq:idealgas}
    P = \frac{\rho k_\mathrm{B} T}{\mu m_\mathrm{H}},
\end{equation}
where $k_\mathrm{B}$ is the Boltzmann constant, $m_\mathrm{H}$ the mass of a hydrogen atom, and $\mu$ the mean molecular weight. We allow $\gamma$ and $\mu$ to change depending on the formation of H$_2$, as is done in \citet{Siess2022} and \citet{Vermeulen2025}.

\subsection{Numerical implementation of pulsations}
\label{method:pulsations}

\subsubsection{Initial hydrostatic profile}
In  our framework the AGB star is represented by a sink particle, that is,  a point mass that interacts with the gas only through gravity and accretion. This sink particle is surrounded by boundary particles whose position and velocity are imposed. The boundary particles provide the pressure gradient that prevents particles located above these layers from being accreted by the sink. On top of these boundary particles, we deposit layers of particles that represent the outer stellar envelope from which material is subsequently ejected. Pulsations are triggered by imposing a sinusoidal motion on the boundary layers. 

The simulation starts by establishing an initial hydrostatic equilibrium in the extended atmosphere of the AGB star, described by solving 
\begin{equation}
\label{eq:hydrostaticeq}
    \frac{1}{\rho}\frac{\mathrm{d} P }{\mathrm{d}r } = -\frac{GM_\star}{r^2},
\end{equation}
where $G$ is the gravitational constant, $M_\star$ the stellar mass, and $r$ the distance from the sink particle. One could in principle solve for the hydrostatic density profile; however, for AGB stars this approach yields very steep density profiles in the region of interest \citep[see, e.g. Appendix~B of][]{Boulangier2019}. Since resolution in the outer regions of the atmosphere is the aim, this approach is difficult in SPH. Instead, and also to allow additional flexibility in the initial setup, we assume a parametrized density profile of the form 
\begin{equation}
\label{eq:rhor}
    \rho(r) = \rho_0 \left( \frac{r_\mathrm{min}}{r} \right)^\alpha,
\end{equation}
where $\rho_0$ and $\alpha$ denote the surface density and steepness of the density profile, respectively, both of which are treated as free parameters. The quantity $r_\mathrm{min}$ is the location of the innermost boundary layer, which is always assumed, for simplicity, to be equal to the stellar radius.

The placement of the particle shells in hydrostatic equilibrium works as follows. Let  $N_i$ be the number of particles on shell $i$, $m_\mathrm{p}$ the mass of the particles, and $r_i$ the radial location of the shell. The mass of shell $i$ is 
\begin{equation}
    \delta M_i = N_i m_\mathrm{p} = 4\pi r_i^2 \rho_i \delta r_i,
    \label{eq:shell_mass}
\end{equation}
where $\delta r_i$ is the shell thickness. Following \cite{Siess2022}, we impose that the radial separation between two consecutive shells is of the order of the tangential separation between neighbouring particles within a shell, $d_\perp$. To this end, we introduce a dimensionless wind shell spacing parameter $w_{\mathrm{ss}}$ (taken equal to 1) such that
\begin{equation}
  \delta r_i =  w_{\mathrm{ss}} d_{\perp,i}.
  \label{eq:w_ss}
\end{equation}
In the limit of a large number of particles per shell, the mean tangential separation can be approximated as  
\begin{equation}
    d_{\perp,i} \approx r_i \left(\frac{4\pi}{N_i}\right)^{1/2} = \frac{\delta r_i}{w_{\mathrm{ss}}}.
    \label{eq:d_perp}
\end{equation}
Combining Eqs.~\eqref{eq:rhor}--\eqref{eq:d_perp} yields
\begin{equation}
    N_i^{3/2} = (4 \pi)^{3/2}~w_{\mathrm{ss}}\, \rho_0~r_{\mathrm{min}}^\alpha~r_i^{3-\alpha} m_\mathrm{p}^{-1}.
\end{equation}
From this expression, we obtain the recurrence relation for the number of particles on successive shells
\begin{equation}
        N_{i+1} = \left\lfloor N_{i} \left( \frac{r_{i+1}}{r_i} \right)^{\frac{2(3 - \alpha)}{3}} \right\rfloor.
        \label{eq_Ni}
\end{equation}
Starting from the mass of the gas particles $m_\mathrm{p}$, the initial value $N_0$ is determined for the innermost shell. Next, the recurrence relation is iterated outwards with the location of the next shell given by $r_{i+1} = r_i+d_{\perp,i}$. The procedure is repeated until the outermost shell provides less than $1\%$ of the total mass (requiring $\alpha > 3$). In this work, we adopt $\alpha = 6$ (see below). In practice, using a value of $m_\mathrm{p} = 5\times10^{-12}$ M$_\odot$ results in the initial profile extending to $\approx 2$~au, a total number of gas particles of $\approx 1.6\times 10^6$, and boundary particles $\approx4\times 10^5$. In Appendix~\ref{appendixB}, we present models with different values for $m_\mathrm{p}$. 

The particles are distributed on each shell using Fibonacci spheres \citep{Gonzalez2010}, which allow an arbitrary number of particles to be placed quasi-uniformly on a spherical surface. This approach offers greater flexibility than the geodesic-sphere tessellation adopted in our previous work, for which only a discrete set of particle numbers is available \citep[see][]{Siess2022}. The shells are rotated with respect to each other to prevent anisotropies from building up.

Once the shell distribution has been established, hydrostatic equilibrium is enforced by solving Eq.~\eqref{eq:hydrostaticeq} subject to the boundary conditions specified by the inner shell radius $r_0 = r_\mathrm{min}$, which is always set to the stellar radius, and an imposed outer pressure $P_\out$. The resulting temperature profile satisfies Eqs.~\eqref{eq:hydrostaticeq} and~\eqref{eq:rhor}, but it does not provide a realistic description of the outer layers of an AGB star, where the temperatures are substantially overestimated. However, this artificial temperature structure is required to maintain sufficient pressure support and prevent particles from penetrating the inner boundary.

For the models presented here, we adopt $\rho_0 = 10^{-12} \ \mathrm{g \ cm^{-3}}$ and $\alpha = 6$. Unlike some previous studies \citep[e.g.][]{Chen2017,Boulangier2019}, these parameters are not calibrated against detailed stellar atmosphere models, which typically yield $\rho_0 \sim 10^{-9} \ \mathrm{g \ cm^{-3}}$. Instead, $\rho_0$ is chosen empirically to yield a realistic mass-loss rate and, in general, the mass-loss rate scales with $\rho_0$, with only a minor deviation due to the cooling of neutral hydrogen (see Sect.~\ref{method:cooling}). As such, these models cannot be used for detailed predictive mass-loss estimates. In models that assume higher densities at the inner boundary \citep[e.g.][]{Bowen1988,Boulangier2019}, the density profile typically drops to $\rho \sim 10^{-12} \ \mathrm{g \ cm^{-3}}$ over a very narrow radial extent of order $\sim 10^{-2}$~au \cite[see, e.g. Fig.~1 in][]{Bowen1988}. Resolving such a steep density gradient, whilst retaining sufficient resolution in the outflow, is prohibitively difficult with SPH at an affordable computational cost. Consequently, our models may be interpreted as representing the stellar atmosphere beginning just outside this sharp density transition. 

Increasing the value of $\alpha$, that is,  a steeper initial density profile, generally reduces the mass-loss rate, but its primary effect is near the inner boundary. Test simulations show that, particularly in close binaries, steep density and pressure gradients along the boundary layers associated with a higher value for $\alpha$ allow gas particles to penetrate the boundary layers and to be accreted by the sink particle. This unphysical behaviour is largely mitigated by adopting lower values of $\alpha$, which produce a smoother inner density profile. 

\subsubsection{Oscillating inner boundary}
 
We set the particles in the five innermost shells as boundary particles. The positions and velocities of these particles are then prescribed according to
\begin{align}
\label{eq:osc}
    r_i(t) &= r_{\mathrm{eq},i} + \Delta R \sin(\omega t + \phi_0), \\
    \varv_i(t) &= \varv_\mathrm{p} \cos(\omega t + \phi_0),
\end{align}
where $r_{\mathrm{eq},i}$ is the equilibrium radius of particle $i$, $\omega = 2\pi/P_\mathrm{puls}$ is the angular pulsation frequency, $\phi_0$ is a phase offset, and $\varv_\mathrm{p}$ is the piston velocity amplitude. The corresponding radial displacement amplitude is given by $\Delta R = \varv_\mathrm{p} P_\mathrm{puls} / (2\pi)$. The pulsation period is determined from the period--mass--radius relation of \citet{Ostlie1986}, given by
\begin{equation}
\label{eq:period}
    \log_{10}P_\mathrm{puls} = -1.92 - 0.73 \log_{10}M_\star + 1.86 \log_{10} R_\star. 
\end{equation}
All simulations start at a minimum radius, which corresponds to a phase offset of $\phi_0 = -\pi/2$. This choice ensures that the hydrostatic solution is fulfilled at maximal contraction, preventing gas particles from penetrating the boundary layers. It also guarantees that the boundary particles begin with zero velocity and subsequently accelerate smoothly into the overlying, initially static atmosphere.

\subsubsection{Replenishing the atmosphere}

As gas particles are ejected into the wind, the shocks produced by particle–particle collisions progressively weaken due to the decreasing density of material available to be shocked. To sustain a continuous outflow, new gas particles are therefore injected at regular time intervals $\Delta t_\mathrm{reinj}$. Injection occurs just outside the outermost boundary shell, given by
\begin{equation}
    r_\mathrm{inj}(t) = r_\mathrm{b,out} + \Delta r_{\mathrm{b}+1} + \Delta R \sin(\omega t + \phi_0),
\end{equation}
where $r_{\mathrm{b,out}}$ is the radius of the outermost boundary shell, and $\Delta r_{\mathrm{b}+1}$ is the mean tangential separation of the outermost boundary shell at the instantaneous position $r$, determined from Eq.~\eqref{eq:d_perp}. The pressure and therefore the internal energy of the newly injected particles are obtained by interpolating the one-dimensional hydrostatic stellar profile at $r_\mathrm{inj}$. Injected particles are assigned a radial velocity $\varv(t) = \varv_\mathrm{p} \cos(\omega t + \phi_0)$,  which matches the instantaneous boundary motion. Mass conservation is enforced by subtracting the injected mass from the AGB sink particle.

To determine the number of particles that need to be injected, we proceed as follows. We first evolve the simulation with a constant number of particles for several pulsation cycles to remove the initial transient when particles first expand into an empty domain, and to ensure that the wind has reached its terminal velocity, so the mass-loss rate has relatively converged. We then enter an acquisition phase lasting two pulsation periods, during which we record the number of particles that have become unbound $N_\mathrm{u}$ during the interval, that is,  those satisfying
\begin{equation}
\label{eq:e_tot}
e_{\mathrm{tot}} = e_\mathrm{kin} + e_\mathrm{pot} + e_\mathrm{thermal} > 0, 
\end{equation} 
with $e_\mathrm{kin}$ the kinetic energy, $e_\mathrm{pot}$ the potential energy, and $e_\mathrm{thermal}$ the thermal energy. The mean mass flux is then computed as $\langle \dot{M} \rangle = m_\mathrm{p}  N_\mathrm{u} / \Delta t$. The number of particles injected every $\Delta t_\mathrm{reinj}$ is given by
\begin{equation}
    N_\mathrm{inj} = \left\lfloor\frac{\langle \dot{M} \rangle \, \Delta t_\mathrm{reinj}}{m_\mathrm{p}}\right\rfloor.
\end{equation}
The interval $\Delta t_\mathrm{reinj}$ is a free parameter, for which we adopt a value of $P_\mathrm{puls}/40$. Varying the value between $P_\mathrm{puls}/30$ and  $P_\mathrm{puls}/50$ has little influence on the results. If it is chosen too large, so that only a few injection events occur per pulsation period, a large number of particles is injected at once, leading to a density wave that travels outwards. This density wave is avoided by injecting fewer particles more often. 

For binary models, the particle injection rate is fixed to the value derived from the corresponding single-star simulation. Consequently, comparisons of mass-loss rates between the single and binary models are of limited interest, as the imposed injection rate largely sets the mass-loss rate in the binary calculations. Only minor deviations arise from accretion onto the secondary and the formation of circumsecondary or circumbinary disks. Adopting the same injection rate in the binary models was primarily motivated by numerical considerations. Estimating the injection rate self-consistently from Eq.~\eqref{eq:e_tot} would require long integration times to reach a quasi-steady state, during which the atmosphere could become significantly depleted. Given the strong sensitivity of the mass-loss rate to the adopted boundary conditions (Sect.~\ref{section:resultssinglestar}), we did not pursue a more elaborate determination of the injection rate. Consequently, the mass-loss rates quoted for the binary models should not be regarded as predictive.

\subsection{Treatment of dust}
\label{method:dust}
We prescribe the dust temperature with a simple power law, given by 
\begin{equation}
\label{eq:Tdust}
    T_\mathrm{dust} = T_\star \left(\frac{R_\star}{r} \right)^\epsilon,
\end{equation}
where $T_\star$ and $R_\star$ are the effective stellar temperature and radius, respectively, and $\epsilon$ is a dimensionless parameter smaller than unity, adopted here as $\epsilon=0.5$. This approximation produces dust temperatures that are higher than those obtained in more realistic models \citep{Hofner2016,Hofner2022}, thereby shifting the dust-formation region further from the star (see Sect.~\ref{section:resultssinglestar}). For computational simplicity, the dust opacity, $\kappa$, is evaluated following \citet{Bowen1988} and is given by
\begin{equation}
    \kappa(T_{\mathrm{dust}}) = \frac{\kappa_\mathrm{max}}{1 + \exp\!\left(\dfrac{T_{\mathrm{dust}} - T_\mathrm{cond}}{\delta T}\right)} + \kappa_\mathrm{gas},
\end{equation}
where $T_\mathrm{cond}$ is the dust temperature below which grains condense, $\delta T$ characterizes the temperature interval over which the condensation transition occurs, and $\kappa_\mathrm{gas}$ is a constant gas opacity. In all simulations, we adopt  $\kappa_\mathrm{gas} = 4\times10^{-4}$~cm$^2$~g$^{-1}$ and $\delta T = 60$~K. The maximum dust opacity $\kappa_\mathrm{max}$ is defined as
\begin{equation}
\label{eq:kappa_max}
    \kappa_\mathrm{max} = f_\Gamma \, \frac{4\pi G M_\star c}{L_\star},
\end{equation}
where $c$ is the speed of light, $L_\star$ is the luminosity of the star, and $f_\Gamma$ is the ratio of radiation to gravitational acceleration and is set to $f_\Gamma=0.95$, consistent with \citet{Bowen1988}. The radiative acceleration of the particles is then given by 
\begin{equation}
    a_\mathrm{rad} = \frac{ \kappa(T_\mathrm{dust}) L_\star}{4 \pi  c r^2}.
\end{equation}
The assumed dust temperature profile, Eq.~\eqref{eq:Tdust}, implies that the radiative acceleration becomes a simple function of the distance to the AGB star and that it is constant throughout time.

\subsection{Cooling}
\label{method:cooling}

Adequate radiative cooling is essential for capturing key dynamical features, such as the formation of accretion disks around companions. In our models, the radiative cooling term, $\Lambda_\mathrm{cool}$, includes two contributions. The first arises from cooling by neutral hydrogen, which, following \citet{Spitzer1978} and \citet{Cen1992}, is given by
\begin{equation}
    \Lambda_{\mathrm{H}\,\textsc{i}} = -\,\frac{7.3\times10^{-19}\,n_\mathrm{e}\,n_\mathrm{H}\,e^{-118400/T}}{\,\rho \left(1+\sqrt{T/10^5} \right)} \quad \mathrm{erg\, g^{-1}\,s^{-1}}.
\end{equation}
This cooling is active above 3000~K and becomes dominant for $T > 8000$~K. It is  particularly efficient in the vicinity of the companion, where high temperatures are reached, and is essential to enable the formation of accretion disks \citep{Malfait2024a}. 

In addition, we include the cooling prescription devised by \cite{Bowen1988} to account for the heat transfer between the dust and the gas 
\begin{equation}
    \Lambda_\mathrm{Bowen} = -\frac{3R\rho}{2\mu}\frac{T - T_\mathrm{dust}}{C'},
\end{equation}
where $R$ is the gas constant and $C'$ is a constant that sets the efficiency of the heat exchange. In this work we adopt $C' = 3 \times 10^{-5}$ g s cm$^{-3}$.

If radiative cooling is applied everywhere in the simulation, the initial hydrostatic equilibrium, constructed without radiative transfer, cannot be maintained, causing the gas to collapse onto the boundary layers. Following \citet{Landri2024}, to avoid this behaviour, cooling is activated only beyond a prescribed radial distance from the AGB star. However, in the presence of pulsations, it is not straightforward to define a fixed radius beyond which cooling should operate. We therefore adopt an energy-based criterion, whereby cooling is applied only to particles that become unbound, that is, whose total specific energy, given by Eq.~\eqref{eq:e_tot}, is positive. In this case, $e_\mathrm{pot}$ only refers to the potential energy of the AGB star, such that particles around the companion can cool, which is necessary for accretion disks to form. 

\subsection{Simulation setup}
\label{method:setup}

In all models, the primary AGB star is represented by a sink particle with a mass of $M_\star = 1.5 \ \mathrm{M}_\odot$, an effective temperature of 3000~K, and a radius  $R_\star = 1.267$~au. The luminosity is determined from the Stefan--Boltzmann law. Combining these parameters with Eq.~\eqref{eq:kappa_max} yields a maximum dust opacity of $\kappa_\mathrm{max} \approx 3.4$~cm$^2$~g$^{-1}$. The stellar radius coincides with the radius of the inner boundary sphere, while the accretion radius of the primary is set well within this boundary. Since no particles enter the boundary region, the choice of accretion radius has no effect on the results. The star is assumed to be non-rotating. The mass of the gas particles is $5\times10^{-12}\ \mathrm{M}_\odot$ (see also Appendix~\ref{appendixB}). The standard parameters adopted throughout the grid are summarized in Table~\ref{tab:parameters}. The companion is modelled as a sink particle with a mass of $1.0 \ \mathrm{M}_\odot$ and an accretion radius of 0.1~au, comparable to the values adopted by \citet{Saladino2018} and \citet{Lee2022}. While resolving the accretion disks would require a much smaller value of $R_{\mathrm{s,accr}}$ \citep{Malfait2024a}, our focus here is on the impact of pulsation on the global outflow morphology. 

\begin{table}[!htbp]
    \caption{\label{tab:parameters} Overview of the initial setup parameters, constant over all the binary models. }
    \begin{center}
        \begin{tabular}{l l l} 
        \hline \hline \rule[0mm]{0mm}{3mm} 
        Parameter &  Unit  & Value \\
        \hline \rule[0mm]{0mm}{3mm}
         $M_\star$  & [M$_\odot$]   & 1.5 \\ 
         $\ T_\star$  & [K]           & 3000 \\
         $\ R_\star$  & [au]          & 1.267 \\
         $\ R_{\star,\mathrm{accr}}$  & [au]          & 0.2 \\
         $\ L_\star$  & [L$_\odot$]   & 5317 \\
         $\ P_{\mathrm{puls}}$  & [d]           & 303 \\
         $\ \rho_0$             & [g cm$^{-3}$] &  $1\times10^{-12}$\\
         $\ m_\mathrm{p}$       & [M$_\odot$]   & $5\times10^{-12}$ \\
         $\ \alpha$             & [ . ]         & 6 \\
         $\ M_\mathrm{s}$       & [M$_\odot$]   & 1 \\ 
         $\ R_\mathrm{s, accr}$ & [au]          & 0.1 \\
        \hline 
    \end{tabular}
    \end{center}
    {\textbf{Notes.} \footnotesize{$M_\star$, $T_\star$, $R_\star$, $L_\star$, and $R_{\star,\mathrm{accr}}$ are the AGB star initial mass, effective temperature, effective (equilibrium) radius, luminosity, and accretion radius, respectively. $P_{\mathrm{puls}}$ is the pulsation period, $\rho_0$ is the surface density, $m_\mathrm{p}$ is the mass of the gas particle, and  $\alpha$ is the density power law. Finally, $M_\mathrm{s}$ and $R_\mathrm{s, accr}$ are the initial mass and accretion radius of the companion, respectively.}}
\end{table}

\section{Single-star models}
\label{section:resultssinglestar}

We computed four single-star models with different values of the key parameters governing the outflow: the piston amplitude, $\varv_\mathrm{p}$, the condensation temperature, $T_\mathrm{cond}$, and the pulsation period, $P_\mathrm{puls}$. We considered piston amplitudes of 2 and 4 km~s$^{-1}$, and condensation temperatures of 1200 and 1500~K, representative of O-rich and C-rich dust, respectively \citep[e.g.][]{GailSedlmayr2013}. For the adopted dust temperature profile, Eq.~\eqref{eq:Tdust}, these values correspond to condensation radii of approximately 8 and 5~au ($\sim6.2$ and $4 \ R_\star$). Such radii are comparable to those obtained by \citet{Mohamed2012}, although detailed radiative-transfer calculations predict dust formation considerably closer to the star, typically at $1.5$--$2\ R_\star$ \citep{Hofner2016,Hofner2022}. The location of the condensation front determines where the radiation pressure on the dust begins to accelerate the gas and, therefore, directly influences the wind dynamics. Finally, we considered pulsation periods of 303 and 500 days. The latter does not satisfy Eq.~\eqref{eq:period}, but is included to facilitate comparison with previous studies. The model parameters are summarized in Table~\ref{tab:singles}. 

\begin{figure}[!hbtp]
    \centering
    \includegraphics[width=1\linewidth]{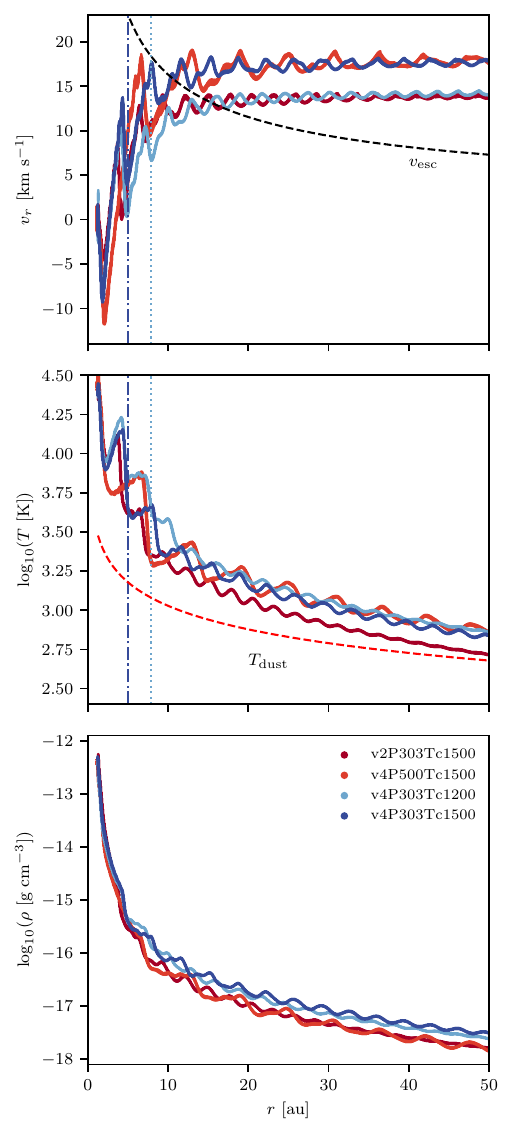}
    \caption{Top: Radial velocity and local escape velocity. Middle: Gas and dust temperature profiles. Bottom: Density profile. In the top and middle panels, the dotted and dash-dotted blue lines mark the locations where the dust temperature reaches the condensation temperatures of 1200~K (at 8~au) and 1500~K (at 5~au), respectively. All profiles are shown after 70 pulsation periods. All particles, except boundary particles, are plotted. }
    \label{fig:single_star}
\end{figure}

In Fig.~\ref{fig:single_star}, the radial velocity (top), temperature (middle), and density (bottom) profiles of all single-star models are shown after 70 pulsation periods, at maximal compression. In all models, the periodic shocks generated by the pulsating inner boundary are clearly visible in every quantity and remain discernible out to distances exceeding 50~au. This behaviour differs from previous 3D simulations, where individual shocks dissipate at much smaller radii. For example, in Fig.~2 of \citet{Chen2017} and Fig.~8 of \citet{Aydi2022}, the shock structure has largely smoothed out within $\sim$10~au, although the simulation setup between these models also differs significantly. 

\begin{figure}[!hbtp]
    \centering  \includegraphics[width=1\linewidth]{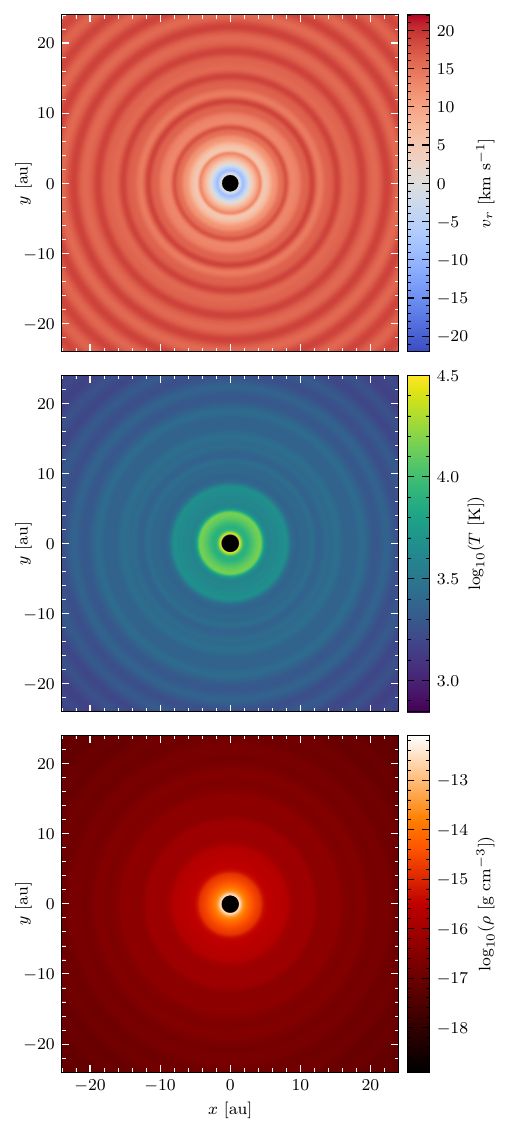}
    \caption{Top: Radial velocity profile. Middle: Temperature profile. Bottom: Density profile. All panels are slices through the $x$--$y$ plane for the v4P303Tc1500 model. All profiles are shown after 70 pulsation periods have passed. }
    \label{fig:single_star_slice}
\end{figure}

\begin{table*}[!t]
    \caption{\label{tab:singles} Single-star model parameters and resulting wind properties.}
    \begin{center}
        \begin{tabular}{c c c c c c c}
        \hline \hline \rule[0mm]{0mm}{3mm}
        Model name & $\varv_\mathrm{p}$ [km s$^{-1}$] & $P_\mathrm{puls}$ [d] & $T_\mathrm{cond}$ [K] & $\varv_\infty$ [km s$^{-1}$] & $\dot{M}$ [$10^{-7}\ \mathrm{M}_\odot \ \mathrm{yr}^{-1}$] & $n$ [$10^{6}$] \\
        \hline \rule[0mm]{0mm}{3mm}
         v4P303Tc1500 & 4 & 303 & 1500 & 17.8 & 6.1 & 8.0 \\
         v4P303Tc1200 & 4 & 303 & 1200 & 14.3 & 4.2 & 5.8 \\
         v2P303Tc1500 & 2 & 303 & 1500 & 13.9 & 2.7 & 4.4 \\
         v4P500Tc1500 & 4 & 500 & 1500 & 18.0 & 3.1 & 7.1 \\
        \hline
    \end{tabular}
    \end{center}
    {\textbf{Notes.} \footnotesize{Single-star models with their characteristic input values and the resulting terminal wind velocity $\varv_\infty$, mass-loss rate $\dot{M}$, and number of particles $n$ at the end of the simulation. The model names are set in such a way that the characteristics can be deduced from them, with ‘v…’ denoting the piston velocity in km s$^{-1}$, ‘P…’ denoting the period in days, and ‘Tc…’ denoting the dust condensation temperature in K.}}
\end{table*}

In the velocity profile, the pulsation shocks and the differences between the models are the most pronounced. In the inner region ($r < 5$~au), the piston pushes material but the velocity remains below the escape velocity. The material therefore falls back towards the star and is compressed before being pushed outwards again. Once the gas reaches the radius at which the dust temperature drops below $T_{\rm cond}$, radiation pressure on dust grains efficiently accelerates the outflow. Both the v4P303Tc1500 (dark blue) and v4P500Tc1500 (light red) models reach the condensation radius with higher velocities and are quickly accelerated beyond the escape velocity, passing it after $\approx 10$~au, and reaching terminal wind velocities just below 20 km s$^{-1}$.

Due to the lower piston velocity of model v2P303Tc1500 (dark red), the gas has a lower velocity at the dust condensation radius. The gas passes the escape velocity at $\approx 15$~au, and has a correspondingly lower terminal wind velocity of around 15~km~s$^{-1}$. In the v4P303Tc1200 (light blue) model, the acceleration on dust is activated later, as the condensation radius is located further out. It passes the escape velocity at a distance similar to the v2P303Tc1500 model and reaches a similar lower terminal wind velocity. The amplitude of the shock waves is very similar to that of \citet{Bowen1988}, with the innermost shock reaching about 10 km s$^{-1}$ and falling back down to $-10$ km s$^{-1}$. The terminal wind velocity for each model is reported in Table~\ref{tab:singles}. 

In the temperature profile, the shocks are similarly pronounced, with very high temperatures for the innermost shocks, reaching $\sim 2\times10^4$~K for the v4P303Tc1500, v4P303Tc1200, and v2P303Tc1500 models, and just under $10^4$~K for the  v4P500Tc1500 model. These values are of the same order of magnitude as those reported in previous studies \citep[see, e.g.][]{Wood1979, Boulangier2019,Aydi2022}. Because the cooling criterion of Eq.~\eqref{eq:e_tot} suppresses radiative losses in this region, the innermost shock behaves essentially adiabatically. The resulting additional thermal pressure contributes to the acceleration of the gas and leads to higher outflow velocities. The high temperatures found between the inner boundary and the innermost shock front, by contrast, are not physical but result from the initial hydrostatic profile imposed (Sect.~\ref{method:pulsations}). Further out in the wind, the gas temperature progressively approaches the adopted dust temperature profile.

In the inner region, the density profile shows a steep drop-off to $\rho \sim 10^{-15}$ g cm$^{-3}$. The most extended innermost shocks are seen in the v4P500Tc1500 model, due to its greatest oscillation amplitude $\Delta R$. Accordingly, the smallest shocks are seen in the v2P303Tc1500 model, where the shock fronts reach less far, due to its smaller oscillation amplitude. The innermost shock fronts of the v4P303Tc1500 and v4P303Tc1200 models nearly coincide, as their oscillation amplitude is identical, but some differences occur at greater distances after radiation pressure on dust is activated. 

The density profiles are qualitatively consistent with the empirical distributions derived from observations, exhibiting a steep decrease in the inner atmosphere and a shallower decline further out \citep{Khouri2024}. Similarly, the inflow and outflow velocities in the inner regions reach $5$--$10$ km\,s$^{-1}$, in agreement with observational estimates \citep{Wong2016,Khouri2024}. At larger distances, the predicted velocities are somewhat higher, although the terminal wind speeds remain comparable to those inferred for AGB winds (see below). In contrast, the gas temperatures are systematically overestimated. This discrepancy likely reflects the simplified thermodynamic treatment adopted here, in particular the absence of detailed radiative cooling processes known to operate in AGB atmospheres and winds \citep[e.g.][]{Woitke1996}, as well as the suppression of cooling in the innermost regions of the model.

For all models, some oscillatory motions are present directly behind the shock fronts, in the post-shock regions, and are especially visible in the radial velocity profiles for the innermost two shocks. This is likely due to the shock capture parameters. Increasing the values of $\alpha^{\mathrm{AV}}_{\mathrm{max}}$ and $\beta^{\mathrm{AV}}$ can effectively reduce these oscillations but will also impact the strength of the shocks themselves (see Appendix~\ref{appendixA}). The same oscillations are visible in the density and temperature profiles as well but are less pronounced.
 
Figure~\ref{fig:single_star_slice} shows the same quantities for model v4P303Tc1500, displayed as slices through the $x$--$y$ plane. All variables exhibit near perfect spherical symmetry. In reality, AGB-star pulsations are not expected to be perfectly spherical. For example, the 3D radiation-hydrodynamic models of \citet{Freytag2008,Freytag2023} show that large-scale convective motions  contribute to wind driving and produce significant departures from spherical symmetry. We return to this limitation and its implications in Sect.~\ref{section:discussion}. 
 
\begin{figure}[htbp]
    \centering
    \includegraphics[width=1\linewidth]{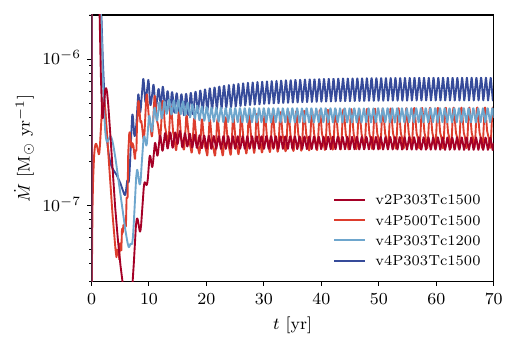}
    \caption{Calculated mass-loss rates of the four single-star models, through a sphere with a radius of 25~au.}
    \label{fig:single_star_mdot}
\end{figure}

In Fig.~\ref{fig:single_star_mdot}, we show the calculated mass-loss rates for the four single-star models. The mass-loss rate is calculated using 
\begin{equation}
    \dot{M} =  \oint_{S} \rho \, \boldsymbol{\varv} \cdot \mathrm{d}\boldsymbol{A} \approx \sum_{i} \rho_i \left( \boldsymbol{\varv}_i \cdot \hat{\boldsymbol{r}}_i\right)\Delta A,
\end{equation}
where $S$ refers to the spherical shell through which the mass flux is evaluated. We discretize the shell $S$ using the HEALPix package \citep{healpix}, which divides the sphere into pixels of equal area $\Delta A$. The unit vector $\hat{\boldsymbol{r}}_i$ points to the centre of each $\Delta A$. The shell is placed sufficiently far from the star that the wind velocity exceeds the local escape velocity everywhere. Guided by Fig.~\ref{fig:single_star}, we adopt a radius of 25~au. In Fig.~\ref{fig:single_star_mdot}, we first see a strong peak in the mass-loss rate for all models, which is the initial transient of the atmosphere expanding into vacuum. This is the reason that the calculation for the injection  is delayed by multiple periods (see Sect.~\ref{method:pulsations}), as otherwise the number of particles to be injected would be overestimated. This transient is followed by a more gradual increase in the mass-loss rate as material starts to pass through the spherical shell. There is a short period in which the mass-loss rate changes slightly, owing to the activation of the injection routine, during which the strength of the pulsation shocks still varies as it adapts to the replenishment. After this period, the mass-loss rate for each model stabilizes and oscillates around a constant value.

\begin{table*}[!t]
    \caption{\label{tab:orbital} Binary model characteristics and resulting disk parameters.}
    \begin{center}
        \begin{tabular}{c c c c c c c c c c}
        \hline \hline \rule[0mm]{0mm}{3mm}
        Model name & $a$ [au] & $e$ [ . ] & $\varv_\mathrm{p}$ [km s$^{-1}$] & $T_\mathrm{cond}$ [K] & $r_\mathrm{disk}$ [au] & $M_\mathrm{disk}$ [M$_\odot$] & $\varv_\mathrm{w} / \varv_\mathrm{orb}$ & $n$ [$10^{6}$] & $t_{\mathrm{sim}}$ [$P_\mathrm{orb}$]\\
        \hline \rule[0mm]{0mm}{3mm}
         a06e00v4Tc1500           & 6  & 0.0 & 4 & 1500 & 0.61 & $1.9 \times 10^{-7}$  & 0.60 & 8.2  & 6.0 \\
         a06e00v2Tc1500           & 6  & 0.0 & 2 & 1500 & 0.59 & $6.3 \times 10^{-8}$  & 0.46 & 4.6  & 6.0 \\
         a06e00v4Tc1200           & 6  & 0.0 & 4 & 1200 & 0.70 & $1.2 \times 10^{-6}$* & 0.32 & 5.3  & 5.0 \\
         a04e00v4Tc1500           & 4  & 0.0 & 4 & 1500 & 0.67 & $2.3 \times 10^{-6}$* & 0.23 & 5.0  & 6.0 \\
         a12e00v4Tc1500           & 12 & 0.0 & 4 & 1500 & --    & --                     & 1.19 & 11.3 & 3.0 \\
         a06e50v4Tc1500$\dagger$  & 6  & 0.5 & 4 & 1500 & 0.59 & $2.9 \times 10^{-7}$* & 0.07 & 5.7  & 4.0 \\
         a06e50v4Tc1500$\ddagger$ &    &     &   &      & 0.69 & $4.7 \times 10^{-7}$* & 1.35 &      & \\
        \hline
    \end{tabular}
    \end{center}
    {\textbf{Notes.} \footnotesize{Binary models with their characteristic input values and the resulting disk radius $r_\mathrm{disk}$, disk mass $M_\mathrm{disk}$, wind and orbital velocity ratio $\varv_\mathrm{w}/\varv_\mathrm{orb}$, number of particles $n$ at the end of the simulation, and number of orbital periods simulated. The model names are set in such a way that the characteristics can be deduced from them, with ‘a…’ denoting the orbital separation in au, ‘e…’ denoting the eccentricity, ‘v…’ denoting the piston velocity in km s$^{-1}$, and ‘Tc…’ denoting the dust condensation temperature in K. $r_\mathrm{disk}$ and $M_\mathrm{disk}$ are averaged over one pulsation period. *Lower bound, since the value has not converged. $\dagger$ Value at periastron. $\ddagger$ Value at apastron.}}
\end{table*}

The highest mass-loss rate is found for the v4P303Tc1500 model, being $\sim 6\times10^{-7} \ \mathrm{M}_\odot \ \mathrm{yr}^{-1}$ (values for the other models are reported in Table~\ref{tab:singles}). This mass-loss rate corresponds to $\approx 5\%$ of the bound gas in the atmosphere, that is,  gas for which Eq.~\eqref{eq:e_tot} is not satisfied, being expelled every pulsation cycle. Lowering the piston velocity and the condensation temperature, as well as increasing the period, all lead to a decrease in the mass-loss rate, as expected. The resulting combinations of $\dot{M}$ and $\varv_\infty$ are consistent with observational constraints \citep{Ramstedt2020}. However, these values should be interpreted with caution. Both quantities may depend on the adopted particle mass, since the pulsation-driven shocks are intrinsically sensitive to the smoothing length, $h$ (Appendix~\ref{appendixB}). In addition, the mass-loss rate depends on the density normalization, $\rho_0$. As noted in Sect.~\ref{method:pulsations}, changing $\rho_0$ rescales the density structure of the outflow and leads to a corresponding change in the mass-loss rate.
 
\section{Binary models}
\label{section:binarymodels}

We ran a small grid of six binary models with the aim of doing a preliminary investigation of the effect of the addition of pulsations on binary-induced wind morphologies. Our goal is not to do an in-depth study of the parameter space but rather to show the effect of varying the key parameters on the overall morphology. For the six models, we varied the orbital separation $a$, eccentricity $e$, piston velocity $\varv_\mathrm{p}$, and condensation temperature $T_\mathrm{cond}$. We summarize all the parameters of the binary system in Table~\ref{tab:orbital}. All binary simulations use a pulsation period of 303 days.

Figure~\ref{fig:binaries_faceon} presents density slices  through the orbital plane for the six binary models, focusing on the inner 30~au of the outflows. In all cases, the AGB star and the companion are located along the $x$-axis. The corresponding edge-on views are shown in Fig.~\ref{fig:binaries_edgeon}. The large-scale morphology, extending to 150~au, is presented in Figs.~\ref{fig:binaries_faceon_global} and \ref{fig:binaries_edgeon_global} for the orbital and edge-on views, respectively. Slices showing the velocity in the orbital and meridional planes for all models are shown in Figs.~\ref{fig:binaries_faceon_vr} and \ref{fig:binaries_edgeon_vr}, respectively. The a06e00v4Tc1500, a06e00v2Tc1500, and a04e00v4Tc1500 models are all evolved for six orbital periods. For computational reasons, models a12e00v4Tc1500, a06e50v4Tc1500, and a06e00v4Tc1200 have only been evolved for three, four, and five orbital periods, respectively. 
 
\subsection{Model a12e00v4Tc1500}
 
\begin{figure*}[p]
    \centering
    \includegraphics[width=0.99\linewidth]{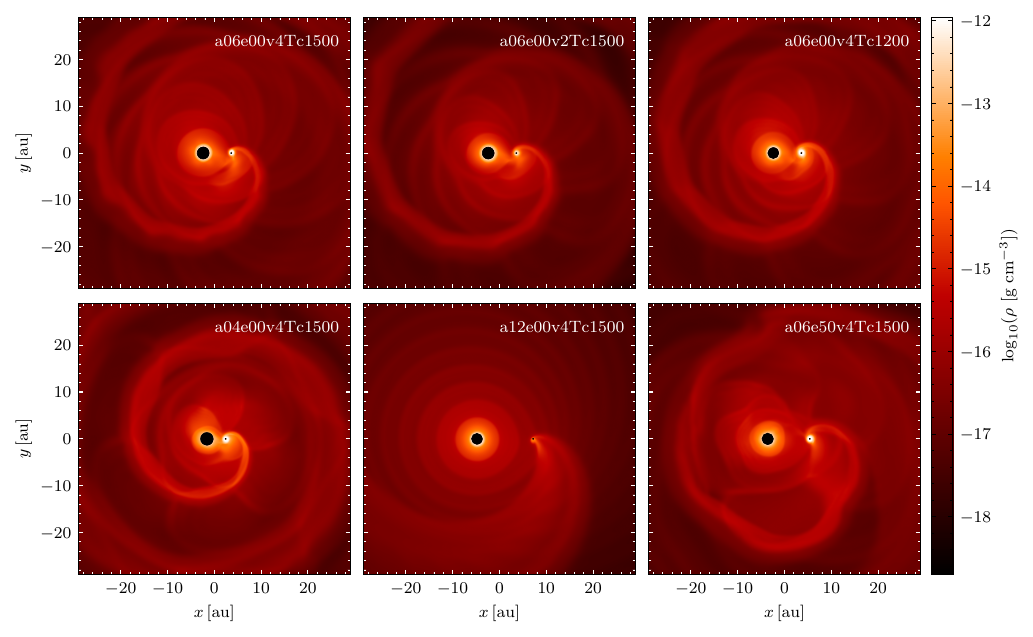}
    \caption{Density distributions in slices through the orbital plane for the six binary models, zoomed into the inner region of the outflow. The model name is shown on each subplot.}
    \label{fig:binaries_faceon}

    \vspace{\floatsep}

    \includegraphics[width=0.99\linewidth]{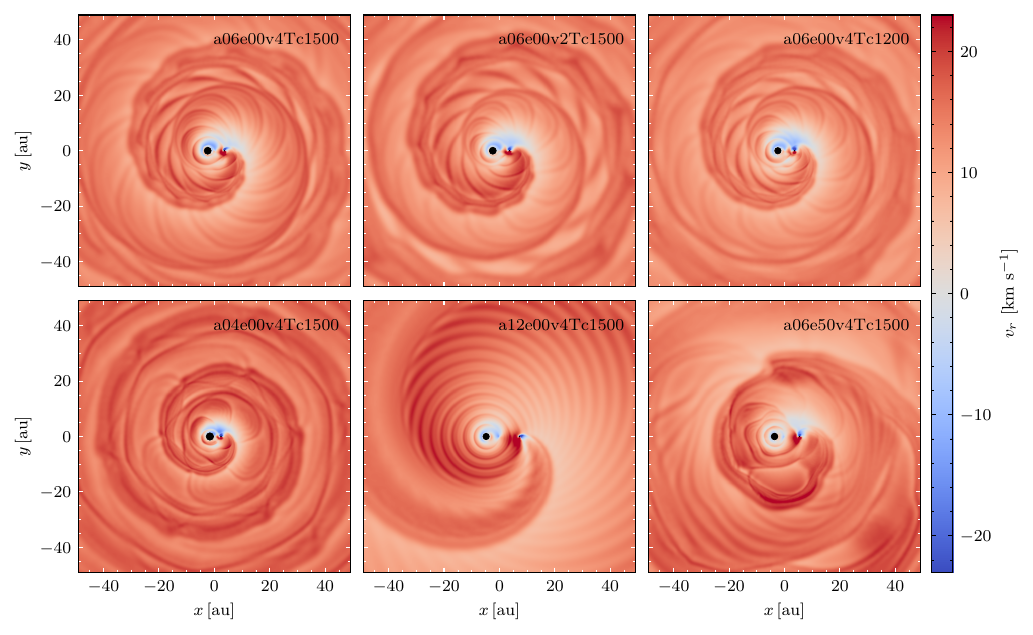}
    \caption{Radial velocity distributions in slices through the orbital plane for the six binary models, zoomed into the inner region of the outflow. The model name is shown on each subplot.}
    \label{fig:binaries_faceon_vr}
\end{figure*}

In the model with the largest separation of 12~au, a wide single spiral structure emerges in the orbital plane (Fig.~\ref{fig:binaries_faceon} bottom centre). The spiral consists of a slower backward spiral edge (BSE) and a faster-moving forward spiral edge (FSE) \citep{Malfait2021}, which are most clearly visible in Figs.~\ref{fig:binaries_faceon_global} and  \ref{fig:binaries_faceon_vr}. The pulsational shocks travel through the spiral, creating a snail-like pattern immediately behind the companion, mainly in the BSE, best visible in the velocity slices. Similar features were reported by \citet[their models 39 and 40]{Aydi2022}, but they dissipate rapidly and are no longer apparent on larger scales. In hierarchical triple simulations, this snail-like pattern also becomes very pronounced \citep{Malfait2024b}. At larger scales, the spiral arm is expected to widen due to the faster outward-moving FSE, and catch up with the BSE, forming a single spiral shock \citep[see, e.g. model v10a25 of][]{Vermeulen2025}. However, our simulations do not extend to sufficiently large radii to capture this evolution. In the edge-on view, the outflow exhibits a series of concentric, banana-shaped arcs (see Fig.~\ref{fig:binaries_edgeon_global}). These structures are characterized by a dense equatorial region associated with the FSE and BSE and narrower extensions towards the poles \citep{Malfait2024b}. At this separation, no permanent accretion disk is formed (see also Sect.~\ref{section:accretiondisks}), although we cannot rule out that an accretion disk could form if we decreased the accretion radius of the secondary.

\subsection{Models a06e00v4Tc1500, a06e00v2Tc1500, and a06e00v4Tc1200}

For the circular models with an orbital separation of 6~au (Fig.~\ref{fig:binaries_faceon} top row), the adopted piston velocity and dust condensation temperature probe different conditions at the location of the companion. As noted above, the dust condensation radius is approximately 5~au for $T_{\rm cond}=1500$~K, and 8~au for $T_{\rm cond}=1200$~K. Hence, the companion resides outside the dust condensation radius in the a06e00v4Tc1500 and a06e00v2Tc1500 models, but remains inside this radius in the a06e00v4Tc1200 model. The mean radial velocity over one pulsation period, at the location of the companion, which we denote as $\varv_\mathrm{w}$, is $\approx 11.5$, $8.9$, and $6.2$ km s$^{-1}$ for the a06e00v4Tc1500, a06e00v2Tc1500, and a06e00v4Tc1200 models, respectively.

The three models give broadly similar morphologies in the inner region (Fig.~\ref{fig:binaries_faceon}), although significant differences appear on larger scales (Fig.~\ref{fig:binaries_faceon_global}). All models exhibit a spiral structure generated by the companion's gravitational wake in the orbital plane. The spiral arms are substantially narrower than in the model a12e00v4Tc1500, but their edges are less smooth. Within the arms, a pattern emerges as pulsation-driven shock fronts periodically travel through the spiral arm. Again, these smaller-scale features become more prominent when looking at the velocity slices (Fig.~\ref{fig:binaries_faceon_vr}). 

In addition to the spiral arm created by the companion, a secondary thinner spiral emerges. Because the pulsating AGB star moves around the CoM, successive pulsation shock fronts propagate along slightly different directions. At the outer edge of the orbit, these shocks gradually merge into a single front, most clearly visible in Fig.~\ref{fig:binaries_faceon_global}. As this process continues, this shock front creates a secondary spiral arm. For the a06e00v4Tc1500 and a06e00v4Tc1200 models, this spiral arm travels outwards and merges with the spiral arm created by the wake of the companion after roughly three quarters of an orbit, forming the inner edge of a singular spiral arm. This happens around ($x=0$~au, $y=-50$~au) for the a06e00v4Tc1500 model, and around ($x=30$~au, $y= 0$~au) for the a06e00v4Tc1200 model. For the a06e00v2Tc1500 model, the spiral arm created by the pulsation shocks moves outwards more slowly because of the lower piston velocity. As a result, it does not merge with the companion-induced wake until after more than one orbital period, with the interaction occurring near ($x=0$~au, $y=60$~au). Beyond $\approx 60$--$70$~au the interactions partially destroy the spiral structure, which becomes difficult to discern. In contrast, the spiral arms remain clearly visible to much larger radii in models a06e00v4Tc1500 and a06e00v4Tc1200.

\begin{figure}[!hbtp]
    \centering
    \includegraphics[width=1.0\linewidth]{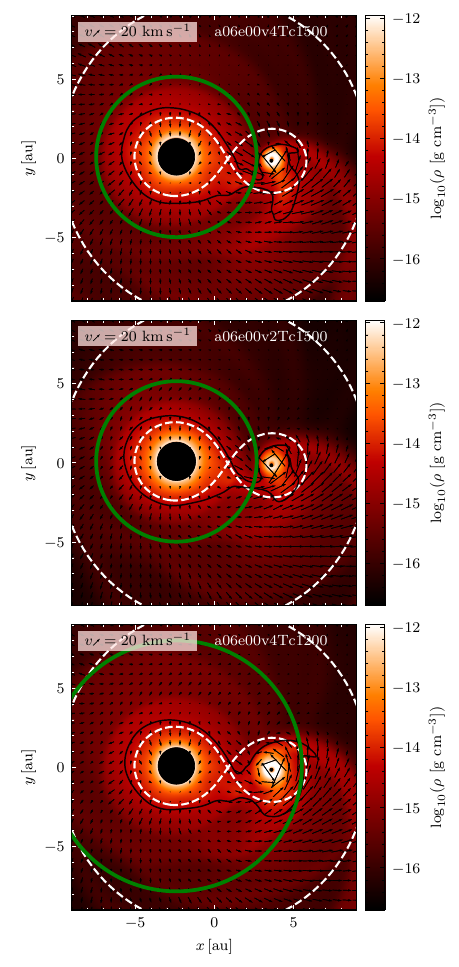}
    \caption{Density distribution in a slice through the orbital plane of models a06e00v4Tc1500 (top), a06e00v2Tc1500 (middle), and a06e00v4Tc1200 (bottom). Black arrows indicate the velocity field. Overplotted are the $L_1$ equipotential surface (dashed white line) and the dust condensation radius (solid green line). Additionally, one density contour is highlighted for $\rho = 4\times10^{-15} \ \mathrm{g \ cm}^{-3}$. }
    \label{fig:WRLOF}
\end{figure}

Figure~\ref{fig:WRLOF} shows the density distribution in the orbital plane for the three models, together with the velocity field, the $L_1$ equipotential surface, the dust condensation radius, and a density contour showcasing the overflowing material. In each case, stellar material lifted by the pulsations fills the Roche lobe and overflows, enabling mass transfer onto the companion via wind Roche lobe overflow (WRLOF). The process of WRLOF arises when the dust condensation radius is located close to or outside the Roche lobe of the mass-losing star \citep{Mohamed2007,Mohamed2012}. In this case, dust has not yet formed within the Roche lobe and radiation pressure therefore remains ineffective, allowing the outflow to retain a relatively low velocity and be efficiently focused towards the companion. However, these results are sensitive to the adopted dust temperature profile. A cooler profile would move the dust-formation region closer to the star, potentially inside the Roche lobe, thereby weakening or even preventing WRLOF.

In the edge-on view (Fig.~\ref{fig:binaries_edgeon_global}) all models contain concentric arc-like structures, corresponding to successive windings of the spiral arm. These arcs are elongated along the $x$-axis in all models but are more triangular in shape for the a06e00v4Tc1500 and a06e00v4Tc1200 models, while approaching a rectangular shape for the a06e00v2Tc1500 model. This difference arises because the contrast between the wind velocity in the orbital and meridional planes is largest for the a06e00v2Tc1500 model, resulting in a more flattened outflow \citep[see][]{Malfait2021}. This becomes very clear in Fig.~\ref{fig:binaries_edgeon_vr}, as the radial velocity in the $z$ direction is a factor of five smaller than in the $x$ direction for the a06e00v2Tc1500 model, while for the other two models the velocity in the $x$ direction is only marginally larger. At smaller scales (Fig.~\ref{fig:binaries_edgeon}), multiple pulsation shocks remain visible for the a06e00v4Tc1500 and a06e00v4Tc1200 models, but only two shock fronts are still discernible for the a06e00v2Tc1500 model, before the spiral arm arcs dominate. Finally, one can see that all accretion disks show some degree of flaring, similar to the accretion disks found by \citet{Lee2022} and \citet{Malfait2024a}. 
 
\subsection{Model a04e00v4Tc1500}
For the model with the smallest orbital separation (bottom left of Figs.~\ref{fig:binaries_faceon} and \ref{fig:binaries_edgeon}), the effects of the pulsations are also the most pronounced. In this configuration, the companion resides well inside the dust condensation radius (located at $\approx 5$~au), and the AGB star is already close to filling its Roche lobe, even without pulsations, leading to periodic overflowing through $L_1$. The presence of such a close companion also strongly deforms the atmosphere, giving rise to a non-spherical ejection.

In the orbital plane, a narrow spiral again emerges. Because the companion is located closer to the AGB star, the spiral winds up more tightly around the orbit, making the interaction of the pulsation shocks through this spiral also more pronounced (again the smaller-scale features become more visible in Fig.~\ref{fig:binaries_faceon_vr}). Similarly to the circular a06 models, a secondary spiral appears due to the merging of consecutive pulsation shock fronts. However, due to the more tightly wound spiral arm, the two spirals merge quickly, after around half an orbit, at ($x=15$~au, $y=12$~au). At larger scales, the spiral arms merge, similar to the a06e00v2Tc1500 model, making them once again difficult to discern. In the edge-on view, concentric triangular arcs appear, similar to those in the a06e00v4Tc1500 model, but more closely spaced owing to the tighter winding of the spiral arm.

\subsection{Model a06e50v4Tc1500}
 
An eccentricity of 0.5 combined with an orbital separation of 6~au gives periastron and apastron distances of 3 and 9~au, respectively, so that the companion moves in and out of the dust condensation radius. In the orbital plane, the spiral no longer follows a simple Archimedean pattern, but instead exhibits a pronounced bend generated during the periastron passage. Additionally, the pulsation-driven shocks strongly deviate from spherical symmetry and develop complex structures as the companion plunges through the extended atmosphere of the AGB star.
 
\begin{figure}[!hbtp]
    \centering
    \includegraphics[width=0.95\linewidth]{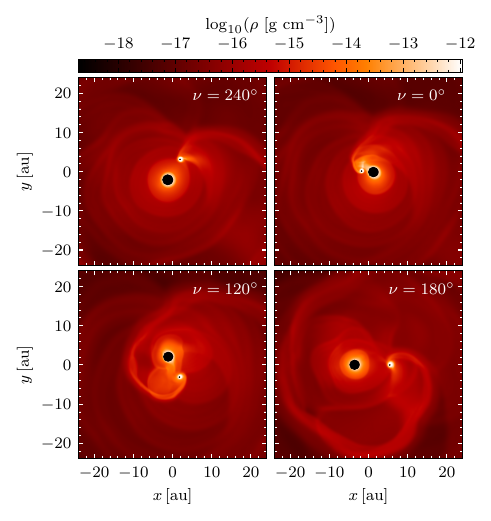}
    \caption{Density distribution in a slice through the orbital plane of model a06e50v4Tc1500 at four orbital phases within one orbital period.}
    \label{fig:eccentric}
\end{figure}

This process is illustrated in Fig.~\ref{fig:eccentric}, where we show the density in a slice through the orbital plane for four different orbital phases, approaching periastron (top left), periastron (top right), approaching apastron (bottom left), and apastron (bottom right). As the companion is approaching periastron, it travels through mostly spherical pulsation shocks, after which it plunges into the extended atmosphere of the star, dragging with it a large amount of material and strongly deforming the atmosphere. As it is moving away from periastron and towards apastron, the piston is pulsating into a strongly deformed atmosphere, thereby giving rise to deformed pulsation shocks. As the companion approaches apastron, the extended atmosphere and the pulsation-driven shock fronts largely recover spherical symmetry. The spiral arm retains a pronounced bend produced during periastron passage, giving rise to a more complex morphology than in the circular models. An accretion disk is also present, though its structure and properties become strongly dependent on the orbital phase (see below).

\subsection{Accretion disks}
\label{section:accretiondisks}
 
All models except a12e00v4Tc1500 develop an accretion disk around the companion, generally flared and showing significant asymmetries. Whether a disk is expected can typically be predicted by comparing the wind speed at the location of the companion, $\varv_{\rm w}$, with the orbital velocity given by
\begin{equation}
    \varv_{\rm orb}^2 = G \left( M_{\rm p} + M_{\rm s} \right)
                    \left( \frac{2}{r} - \frac{1}{a} \right),
    \label{eq:vorb}
\end{equation}
where $\varv_{\rm w}$ is obtained by averaging the radial velocity at $r = a$ over one pulsation cycle in the corresponding single-star model. A disk is expected when the wind is slow enough relative to the orbital motion, that is, for $\varv_{\rm w}/\varv_{\rm orb} \lesssim 1$. The disk masses and radii are measured following \citet{Lee2022} and \citet{Malfait2024a}: the disk scale height is computed in radial bins of width $\Delta r = 0.01$~au along multiple directions originating from the secondary sink particle, and the mass enclosed in the resulting annuli is summed to obtain the total disk mass. The averaged values of $r_\mathrm{disk}$ and $M_\mathrm{disk}$, computed over one pulsation period, as well as the values for $\varv_{\rm w}/\varv_{\rm orb}$ are listed in Table~\ref{tab:orbital}.

\begin{figure}[!hbtp]
    \centering
    \includegraphics[width=0.95\linewidth]{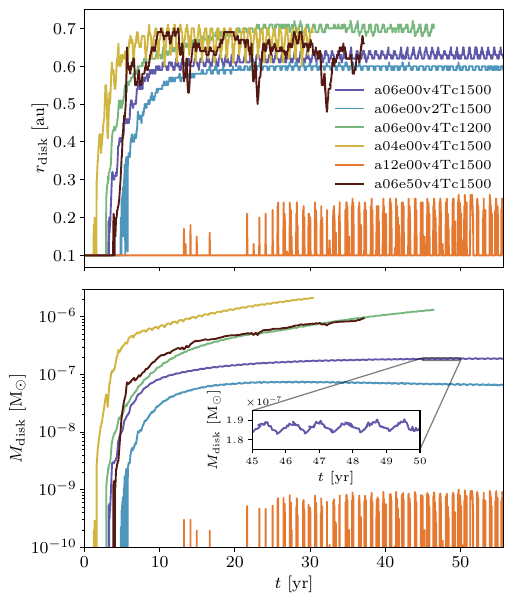}
    \caption{Top: Disk radius as a function of time for all binary star models. Bottom: Estimate of the mass of the disk as a function of time for all binary star models.}
    \label{fig:accretion}
\end{figure}
 
Figure~\ref{fig:accretion} shows the estimated disk radius and the disk mass in the top and bottom panels, respectively. Both quantities exhibit a modulation with the pulsation phase, although the effect is more pronounced in the radius. The disk radii reach a maximum extension of $\approx 0.7$~au in the models a04e00v4Tc1500, a06e00v4Tc1200, and a06e50v4Tc1500. The a04e00v4Tc1500 model exhibits radius variations of $\approx 0.1$~au over a pulsation cycle, whereas the corresponding variations in model a06e00v4Tc1200 are much smaller, with amplitudes of only \(\sim 0.01\)~au. The largest variations occur in model a06e50v4Tc1500, reaching  0.2~au, although these are attributed to the eccentricity of the orbit. The disk radii are somewhat smaller in the a06e00v4Tc1500 and a06e00v2Tc1500 models, remaining between 0.5 and 0.6~au, with variations again on the order of 0.01~au. In contrast, the a12e00v4Tc1500 model does not develop a persistent accretion disk. The transient peaks visible in Fig.~\ref{fig:accretion} are likely associated with the pulsation shocks that reach the companion, temporarily producing a low-mass accretion disk. In general, the disk radii for circular models increase as the value of $\varv_\mathrm{w} / \varv_\mathrm{orb}$ decreases. For an eccentric model, the disk radius decreases when the value of  $\varv_\mathrm{w} / \varv_\mathrm{orb}$ is smallest, as this occurs at periastron when the companion plunges into the extended atmosphere, which partially destroys the disk. However, as the companion moves towards apastron, the gas it takes from the extended atmosphere is allowed to fall into the disk, thereby forming a large accretion disk, regardless of a momentarily large value of  $\varv_\mathrm{w} / \varv_\mathrm{orb}$.  
 
The disk masses follow a similar trend, with the more massive disks found in models a04e00v4Tc1500, a06e00v4Tc1200, and a06e50v4Tc1500, and lower masses in models a06e00v4Tc1500 and a06e00v2Tc1500. Although the disk mass exhibits a modulation with pulsation phase, the effect is substantially weaker than for the disk radius. During a single pulsation cycle, the disk mass typically varies by no more than \(\sim 5\%\). It is worth noting that, despite its lower mass-loss rate, model a06e00v4Tc1200 produces a disk that is nearly an order of magnitude more massive than in model a06e00v4Tc1500. This can be attributed to the companion that resides within the dust condensation radius. The derived disk masses should be considered lower limits, because the accretion radius is set at 0.1~au and, except for models a06e00v2Tc1500 and a06e00v4Tc1500, none of the disk masses have reached a steady state over the duration of the simulation.

\section{Discussion and future work}
\label{section:discussion}
 
\subsection{Comparison with free-wind models}
 
We compare the single-star model v4P303Tc1500 with a free-wind model whose mass-loss rate is equal to that of the pulsating model and whose injection velocity (15 $\mathrm{km \ s}^{-1}$) is such that its terminal wind velocity is also equal. The density, temperature, and velocity profiles of both models are shown in Fig.~\ref{fig:single_star_freewind}. The region within $\sim 10$~au is strongly altered in all quantities, as matter repeatedly falls back and is shocked by the oscillating piston. At larger radii, the density and velocity profiles converge towards those of the free-wind model as the pulsational shock fronts weaken with distance. The temperature, however, remains significantly higher than in the free-wind model. Shock compression and heating, together with the inefficient cooling adopted in the present calculations, particularly in the inner wind region,  prevent the gas from relaxing to the temperatures of the free-wind model. Consequently, the two temperature profiles remain markedly different throughout the computational domain.

For the binary model with the largest separation, a12e00v4Tc1500, the results are qualitatively consistent with previous free-wind simulations of AGB binaries. The radial profiles of the single-star models (Fig.~\ref{fig:single_star_freewind}) have nearly reached a steady state at the location of the companion, and the shock amplitudes are small. This model also exhibits a substantially wider spiral wake than the other binary models presented above. 

For all close binary systems studied here, the spiral arms exhibit additional small-scale structure produced by the residual shock fronts. This effect becomes more pronounced in eccentric systems, where the companion periodically traverses the pulsation-dominated region of the extended atmosphere. Consequently, the morphology can differ substantially from that of free-wind models when the companion resides within the shock-dominated zone, while remaining largely unchanged outside this region.
 
Although the accretion disks exhibit qualitatively similar behaviour, several notable differences emerge. As discussed in Sect.~\ref{section:accretiondisks}, the disk radius and mass become intrinsically time dependent when the companion lies sufficiently close to the AGB star for the disk to be influenced by pulsation-driven shocks. In addition, the feeding of the accretion disk can be  strongly enhanced by mass transfer through the $L_1$ point during WRLOF. Such a mass-transfer channel is absent in free-wind models. Given these differences in the mass-transfer process, the orbital evolution and the transfer of angular momentum could also be impacted \citep{Saladino2019a}. We aim to study this in a forthcoming paper.
 
\subsection{Limitations and future work}
  
As noted in Sect.~\ref{section:resultssinglestar}, oscillatory motion is present in the post-shock regions. This can be largely suppressed by increasing the shock capture parameters $\alpha^{\mathrm{AV}}_\mathrm{max}$ and $\beta^{\mathrm{AV}}$ (see Appendix~\ref{appendixA}). Alternatively, one could move to a Godunov treatment of shock capture within SPH, which can also suppress these oscillatory motions \citep[see, e.g. the Sedov--Taylor tests of][]{Takuhiro2024}.
 
An important first limitation of our models is the assumption of perfectly spherical pulsations, at least in the single-star models. As discussed in Sect.~\ref{section:resultssinglestar}, detailed 3D models of single AGB winds \citep[][]{Freytag2008,Liljegren2018,Freytag2023} predict strong asymmetries in the outflow, arising from large convective motions. Such convective flows have not yet been incorporated into SPH models of pulsating AGB atmospheres. One possible avenue for future work would be to reproduce the large-scale asymmetries reported by \citet{Freytag2023} through a non-spherical deformation of the piston boundary. In this scenario, the companion would interact with an already asymmetric outflow. However, this would come at the cost of additional free parameters, for which little physical reasoning can be found as the asymmetry would be purely numerical.

Another shortcoming of the present models lies in the simplified treatment of dust opacity. We adopt the formalism of \citet{Bowen1988} together with a prescribed temperature law, an approximation that shifts the onset of condensation to larger radii than found in more sophisticated studies (Sect.~\ref{section:resultssinglestar}). Although grain nucleation is already included \citep{Siess2022}, the implementation remains incomplete in the absence of evaporation processes (Dionese et al., in prep.). Extending the current framework to follow both grain growth and destruction, while accounting for stellar pulsations, would provide a much more reliable description of the circumstellar environment in AGB binaries. Such developments would be particularly relevant for the study of the long secondary period (LSP), for which one of the main hypotheses is the periodic obscuration of the AGB star by the dust cloud forming around a low-mass companion \citep{Wood2004,Soszynski_2021,Decin2025}. Ultimately, these improvements should be coupled to a more consistent treatment of radiative acceleration and thermal balance.

A more accurate treatment of dust opacity requires a detailed description of the chemical composition of the gas. However, directly solving the chemical network is computationally prohibitive in 3D hydrodynamical simulations. To overcome this limitation, our aim is to couple \textsc{Phantom} with \textsc{MACE}, a chemistry emulator \citetext{\citealp{Maes2024}; Landri et al., in prep.}. This approach would not only be beneficial to the treatment of  dust nucleation but would also allow the implementation of more sophisticated cooling prescriptions, beyond the H\,\textsc{i} and Bowen cooling currently adopted in our models. In addition, the treatment of the innermost wind region needs to be improved to ensure efficient radiative cooling can take place. A final improvement of the models is the inclusion of gas--dust interaction. This could be achieved using either a two-fluid approach, in which the dust and gas are treated as separate fluids \citep{Laibe2012}, or a one-fluid approach \citep{Laibe2014,Price2015}. Including these interactions would allow radiation pressure acting on dust grains to drive the wind, with momentum subsequently transferred to the gas through drag. This would provide a more physically self-consistent description of the wind-driving mechanism.

An avenue not considered in the present paper is the possibility of a resonance between the pulsation period and the orbital period. This was studied in detail by \citet{Aydi2022}, who found that resonances can give rise to spiral structures in the velocity field, caused by a periodic enhancement of the pulsation shock fronts. Their study was, however, limited to substellar companions, for which both the wind--companion interaction and the motion of the AGB star around the CoM are far weaker than in the models presented here. We aim to investigate this for stellar companions in a future paper.
 
\section{Summary and conclusions}
\label{section:conclusion}

In this paper, we present the implementation of pulsations within the SPH code \textsc{Phantom}. Pulsations are modelled using the piston approach of \citet{Bowen1988}, in which a radially oscillating inner boundary drives shocks through an initially static atmosphere. Dust formation is treated using the prescription of \citet{Bowen1988}, in which the dust opacity increases below a prescribed condensation temperature. Radiation pressure on the newly formed dust then accelerates the gas outwards and drives a stellar wind. In contrast to traditional free-wind models, where the mass-loss rate and injection velocity are specified a priori, both the mass-loss rate and the terminal wind velocity emerge self-consistently from the adopted pulsation and dust parameters. We run four single-star models with different pulsation and dust parameters and validate our results against established one-dimensional models.

A small grid of binary models is run with varying orbital, pulsation, and dust parameters. The wide binary model contains a double-edged spiral wake similar to those obtained with the free-wind approach. For close binaries, a pronounced spiral arm again arises, but additional complexity is introduced by the pulsations. Pulsation shock fronts travelling through the spiral arms generate smaller-scale structures within the spirals. For close circular binaries, the motion of the pulsating AGB star gives rise to a second spiral arm, created by merging pulsational shock fronts, which eventually joins the spiral wake to form a single spiral arm at larger scales. 

Very close and eccentric binaries produce more complex outflow morphologies. In close systems, the extended atmosphere through which the piston moves is deformed by the presence of the companion and by the motion of the AGB star around the CoM. In eccentric systems, the companion periodically plunges into the atmosphere, further perturbing the flow. As a result, the shocks become strongly asymmetric, and the spiral structure develops a markedly more complex morphology. In addition, mass transfer and mass loss proceed in a more realistic way than in the simplified free-wind models. In particular, WRLOF is observed, initiating a stream of mass flowing through $L_1$ onto the companion. These changes to the mass transfer could impact the orbital evolution results, especially for close binaries.

\begin{acknowledgements}
OV acknowledges funding from the Research Foundation -- Flanders (FWO), grant  1173025N.  LS is research director at the F.R.S.-FNRS. ME acknowledges funding from the FWO research grants G099720N and G0B3823N. CL, FD, and LD acknowledge support from the KU Leuven C1 excellence grant BRAVE C16/23/009, KU Leuven Methusalem grant SOUL METH/24/012, and the FWO research grants G099720N and G0B3823N. DD acknowledges support from the European Union (ERC, LSP-MIST, 101040160). The research leading to these results has received funding from the Flemish Government under the long-term structural Methusalem funding programme by means of the project SOUL: Stellar evolution in full glory, grant METH/24/012 at KU Leuven, as well as from the European Research Council (ERC) under the Horizon Europe programme (Advanced Grant agreement N101263603: SOPHIA). While partially funded by the European Union, views and opinions expressed are however those of the author(s) only and do not necessarily reflect those of the European Union or the European Research Council. Neither the European Union nor the granting authority can be held responsible for them. This research has made use of Matplotlib \citep{Matplotlib}, NumPy \citep{Numpy}, and Sarracen \citep{Sarracen}.
\end{acknowledgements}

\bibliographystyle{aa} 
\bibliography{bibl}

\begin{appendix}
\nolinenumbers

\section{Effect of changing the viscosity parameters \texorpdfstring{$\alpha^{\mathrm{AV}}_\mathrm{max}$ and $\beta^{\mathrm{AV}}$}{alpha and beta}}
\label{appendixA}

\begin{figure}[!htbp]
    \centering
    \includegraphics[width=1\linewidth]{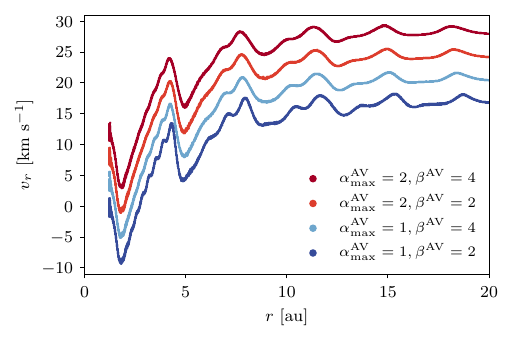}
    \caption{Radial velocity profiles for four different combinations of $\alpha^{\mathrm{AV}}_\mathrm{max}$ and $\beta^{\mathrm{AV}}$, all for the v4P303Tc1500 model. Results are artificially shifted (each time by $4 \ \mathrm{km \ s}^{-1}$) with respect to the default values for comparison purposes.}
    \label{fig:single_star_alphabeta}
\end{figure}

In this section, we investigate the sensitivity of the results to the shock capture parameters by running model v4P303Tc1500 with four different combinations of $\alpha^{\mathrm{AV}}_\mathrm{max}$ and $\beta^{\mathrm{AV}}$ (see Sect.~\ref{method:sph}).  Figure~\ref{fig:single_star_alphabeta} shows the radial velocity profiles of the resulting models, focusing on the innermost few shock fronts. To highlight the post-shock oscillations, only 1\% of the particles are plotted. The profiles have been vertically offset for clarity.

As discussed in Sect.~\ref{section:resultssinglestar}, oscillatory motions are present in the post-shock region. Increasing $\beta^{\mathrm{AV}}$ by a factor of two significantly reduces the amplitude of these oscillations, although they remain visible, particularly after the innermost shock front. Raising $\alpha^{\mathrm{AV}}_\mathrm{max}$ by a factor of two produces an even stronger damping effect, and when both parameters are doubled the oscillations are almost entirely suppressed. However, the increased artificial viscosity also affects the shock structure itself: the shock fronts become slightly broader, their amplitudes are reduced, and their positions are shifted somewhat inwards.

The mass-loss rate changes by up to $2\%$, and the terminal wind velocity by $\approx 0.5$ km s$^{-1}$, across the four models, with increasing $\alpha^{\mathrm{AV}}_\mathrm{max}$ and $\beta^{\mathrm{AV}}$ always lowering the calculated values. The effect on the binary models is expected to be marginal, as the overall morphology is dictated by the velocity at the location of the companion, which is only slightly altered. Furthermore, these post-shock oscillations will be smeared out by the interaction with the companion. In order not to oversmooth either the shocks from the piston or those generated by the interaction with the companion, we chose to keep the default values of $\alpha^{\mathrm{AV}}_\mathrm{max} = 1$ and $\beta^{\mathrm{AV}} = 2$.

\section{Convergence tests}
\label{appendixB}

\begin{figure}[!htbp]
    \centering
    \includegraphics[width=1\linewidth]{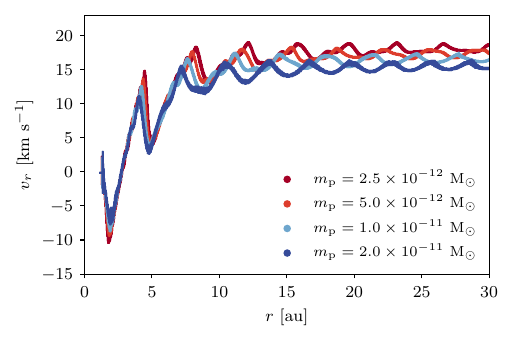}
    \caption{Radial velocity profiles for the v4P303Tc1500 model, considering four different values of $m_\mathrm{p}$.}
    \label{fig:restest}
\end{figure}

To assess the sensitivity of the results to numerical resolution, we performed a series of simulations for the v4P303Tc1500 model with different particle masses, corresponding to different total numbers of SPH particles. The adopted particle masses differ by factors of two and are $m_\mathrm{p} = 2.5$, 5, 10, and $20\times10^{-12}~\mathrm{M}_\odot$. In Fig.~\ref{fig:restest}, we show the resulting radial velocity profiles after 34 pulsation periods, for all considered masses, when the differences are most visible.

Even though the overall behaviour is qualitatively similar across all resolutions, several systematic differences are apparent. In particular, the pulsation shock fronts are located at progressively larger radii as the resolution increases. This behaviour can be understood from the resolution dependence of the smoothing length, $h$, and thus of the kernel support radius, $R_{\rm kern}\cdot h$. At higher resolution, both quantities decrease, causing particles to interact with the piston-driven disturbances at smaller spatial scales. As a result, particles are able to fall back to lower radii before encountering the next shock front (cf. the minima in Fig.~\ref{fig:restest}). The subsequent compression is therefore stronger, leading to more pronounced shocks.
This effect is reflected in the terminal wind velocity, which increases from $\approx 15.5\ {\rm km\ s^{-1}}$ at the lowest resolution to $\approx 18.2\ {\rm km\ s^{-1}}$ at the highest resolution. The magnitude of this change decreases towards higher resolutions, suggesting that the solution is approaching convergence. In contrast, the mass-loss rate does not exhibit a clear systematic trend and varies by less than \(15\%\) over the range of resolutions considered. Because the pulsation mechanism depends explicitly on the smoothing length, strict numerical convergence may not be achievable. The resulting mass-loss rates and terminal wind velocities are listed in Table~\ref{tab:singles_results_res}.

\begin{figure}[!htbp]
    \centering
    \includegraphics[width=1\linewidth]{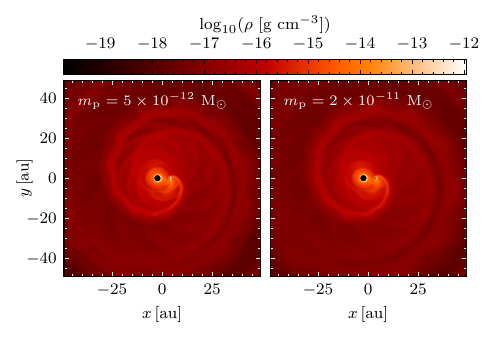}
    \caption{Binary model a06e00v4Tc1500 using $m_\mathrm{p}=5\times10^{-12} \ \mathrm{M}_\odot$ (left) and $m_\mathrm{p}=2\times10^{-11} \ \mathrm{M}_\odot$ (right).}
    \label{fig:restestbin}
\end{figure}

\begin{table}[htbp]
    \caption{\label{tab:singles_results_res} Terminal wind velocity $\varv_\infty$, the mass-loss rates, and the number of particles for the four resolutions. }
    \begin{center}
        \begin{tabular}{c c c c} 
        \hline \hline \rule[0mm]{0mm}{3mm} 
        $m_\mathrm{p} \ [\mathrm{M}_\odot]$ &  $\varv_\mathrm{\infty}$ [km s$^{-1}$] & $\Dot{M}$ [$10^{-7}\ \mathrm{M}_\odot \ \mathrm{yr}^{-1}$] & $n$  [$10^{6}$] \\
        \hline \rule[0mm]{0mm}{3mm} 
         $2.0\times 10^{-11}$ & 15.5 & 5.4 & 0.8 \\ 
         $1.0\times 10^{-11}$ & 16.5 & 5.2 & 1.8 \\ 
         $5.0\times 10^{-12}$ & 17.8 & 6.1 & 3.6 \\ 
         $2.5\times 10^{-12}$ & 18.2 & 6.4 & 6.8 \\ 
        \hline 
    \end{tabular}
    \end{center}
\end{table}
The effect of the resolution on the outflow morphology in the close binary models is expected to be minimal, given that the velocity at the location of the companion is only marginally affected, although with the current implementation of particle injection the mass-loss rate will change accordingly. In Fig.~\ref{fig:restestbin}, we show a slice through the orbital plane of the binary model a06e00v4Tc1500 considering two different values for the particle mass, $m_\mathrm{p}=5\times10^{-12} \ \mathrm{M}_\odot$ (left) and $m_\mathrm{p}=2\times10^{-11} \ \mathrm{M}_\odot$ (right). Qualitatively, the same morphology is obtained. The most prominent difference is the density in the accretion disk, which is significantly lower at the lower resolution, as expected (see, e.g. Appendix~B of \citealt{Malfait2024a}). We selected $m_\mathrm{p}= 5\times10^{-12} \ \mathrm{M}_\odot$ as our fiducial resolution, as it represents the highest resolution at which a small grid of close-binary models could be computed within a reasonable time frame. The most computationally expensive model, a06e50v4Tc1500, required $\approx 8$ weeks on an AMD EPYC 7643 48-core processor using 96 threads. Extending the present study to a substantially larger model grid will therefore likely necessitate the use of larger particle masses, providing a compromise between numerical resolution and computational expense.

\section{Additional figures}
\label{appendixC}

\begin{figure}[htbp]
    \centering  \includegraphics[width=1.0\linewidth]{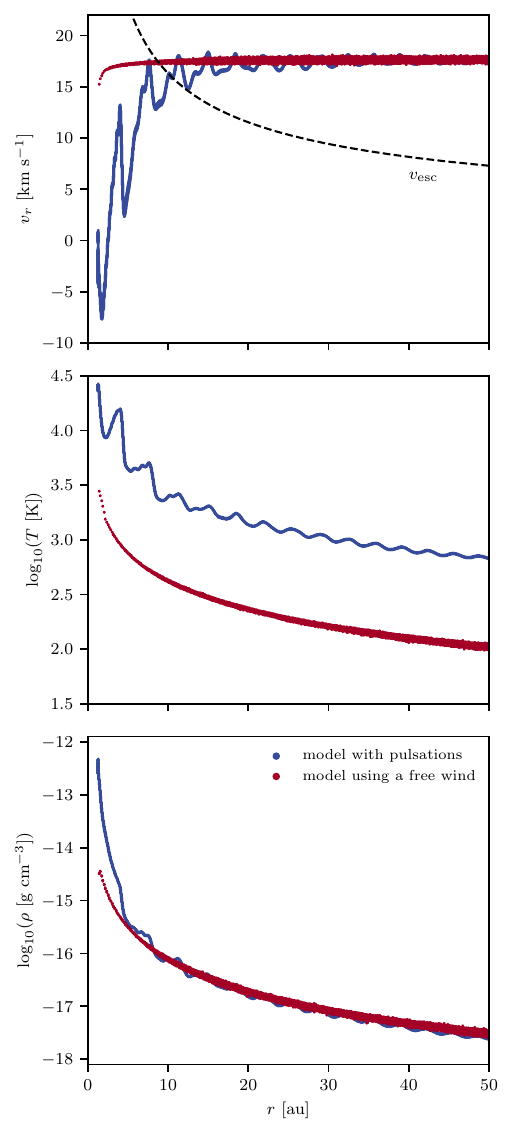}
    \caption{Top: Radial velocity and escape velocity. Middle: Gas temperature. Bottom: Density profile. All panels show model v4P303Tc1500 and a free-wind model.}
    \label{fig:single_star_freewind}
\end{figure}

\begin{figure*}[htbp]
    \centering
    \includegraphics[width=1\linewidth]{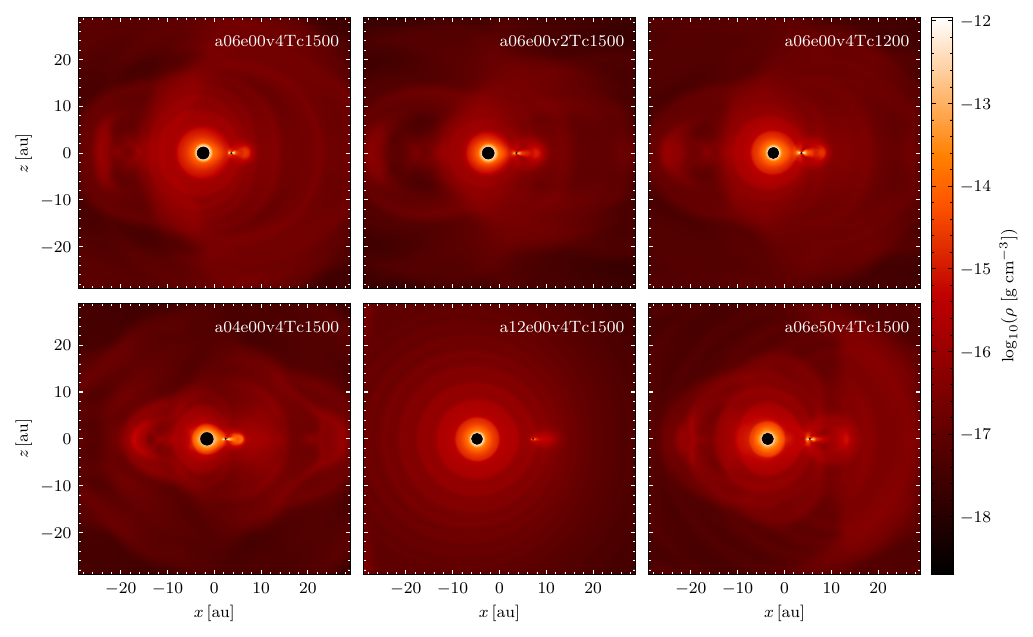}
    \caption{Same as Fig.~\ref{fig:binaries_faceon}, but for slices through the $x$--$z$ plane. }
    \label{fig:binaries_edgeon}
\end{figure*}

\begin{figure*}
    \centering
    \includegraphics[width=1\linewidth]{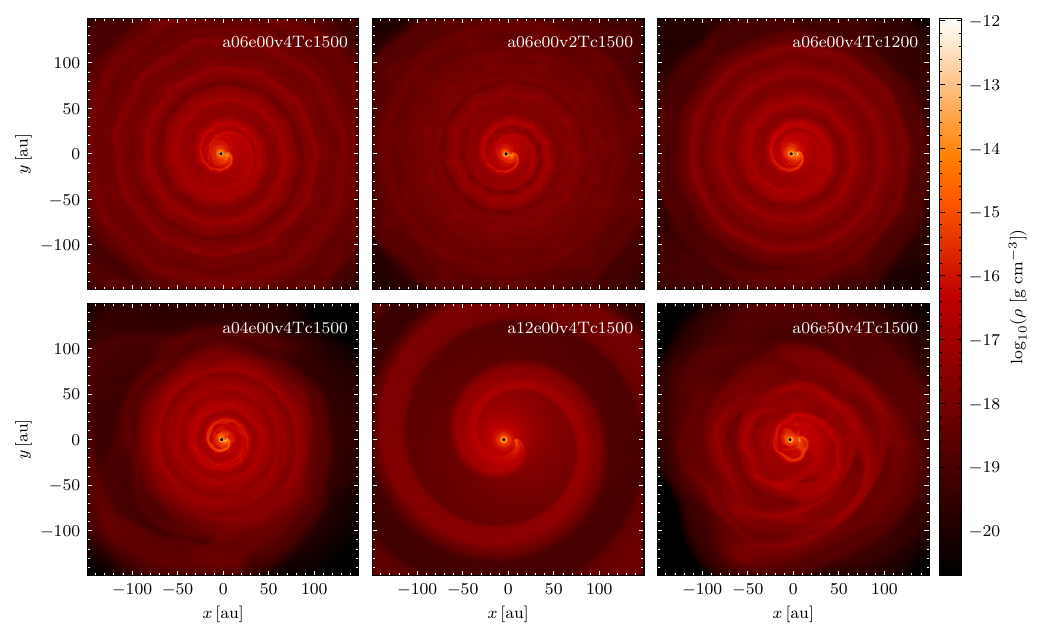}
    \caption{Same as Fig.~\ref{fig:binaries_faceon}, but zoomed out. }
    \label{fig:binaries_faceon_global}
\end{figure*}

\begin{figure*}
    \centering
    \includegraphics[width=1\linewidth]{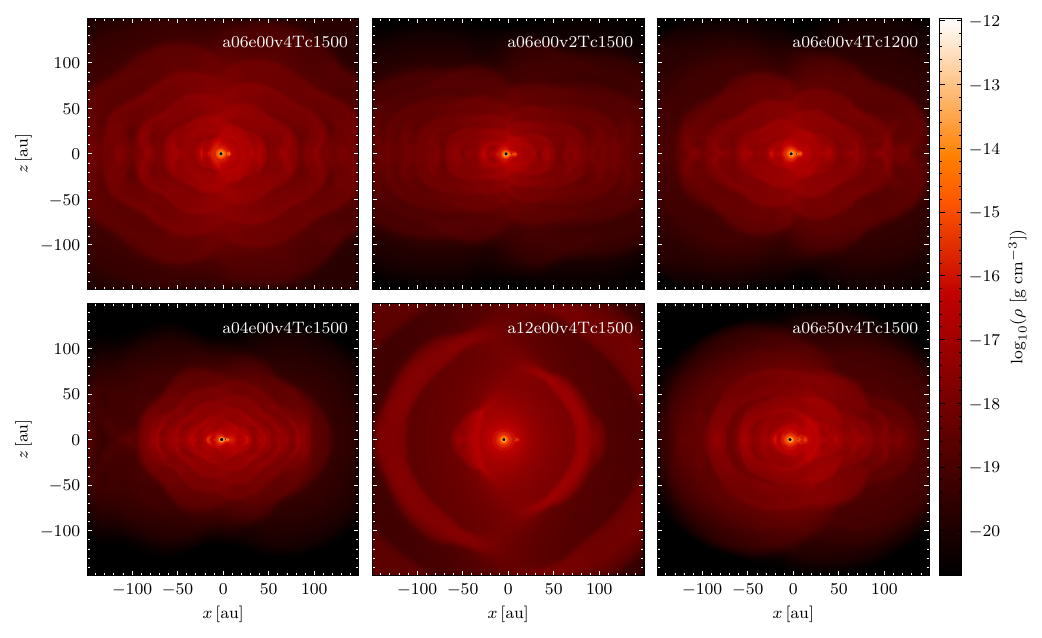}
    \caption{Same as Fig.~\ref{fig:binaries_edgeon}, but zoomed out. }
    \label{fig:binaries_edgeon_global}
\end{figure*}

\begin{figure*}
    \centering
    \includegraphics[width=1\linewidth]{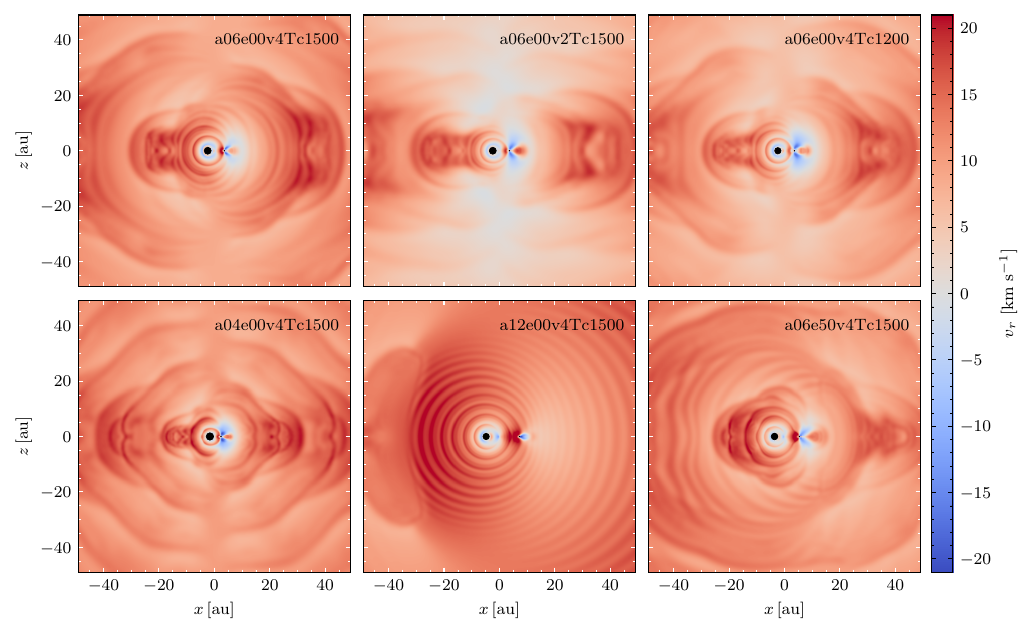}
    \caption{Same as Fig.~\ref{fig:binaries_faceon_vr}, but for slices through the $x$--$z$ plane. }
    \label{fig:binaries_edgeon_vr}
\end{figure*}

This section contains additional figures. Figure~\ref{fig:single_star_freewind} compares the radial velocity (top), temperature (middle), and density (bottom) profiles of model v4P303Tc1500 with those of the corresponding  free-wind model. Figure~\ref{fig:binaries_edgeon} shows meridional slices corresponding to the orbital-plane views in Fig.~\ref{fig:binaries_faceon}. Additional large-scale views of the orbital and meridional planes are presented in Figs.~\ref{fig:binaries_faceon_global} and \ref{fig:binaries_edgeon_global}, respectively. Meridional slices of the radial velocity, corresponding to Fig.~\ref{fig:binaries_faceon_vr}, are shown in Fig.~\ref{fig:binaries_edgeon_vr}.


\end{appendix}

\end{document}